\documentclass[11pt]{article}

\usepackage[T1]{fontenc}
\usepackage[utf8]{inputenc}
\usepackage{lmodern}
\usepackage[margin=2.4cm,top=2.2cm,bottom=2.4cm]{geometry}
\usepackage{amsmath,amssymb,amsthm}
\usepackage{bm}
\usepackage{graphicx}
\usepackage[numbers,sort&compress]{natbib}
\usepackage{booktabs}
\usepackage{longtable}
\usepackage{array}
\usepackage{caption}
\usepackage{enumitem}
\usepackage{float}
\usepackage{placeins}
\usepackage{tikz}
\usepackage[colorlinks=true,linkcolor=blue!45!black,citecolor=blue!45!black,urlcolor=blue!45!black]{hyperref}

\setlist{itemsep=2pt,topsep=3pt,parsep=0pt}

\theoremstyle{plain}

\theoremstyle{remark}

\newcommand{\ii}{\mathrm{i}}
\newcommand{\dd}{\mathrm{d}}
\newcommand{\ee}{\mathrm{e}}
\newcommand{\mb}[1]{\overline{\overline{\mathbf{#1}}}}
\newcommand{\Pir}{\overline{\overline{\Pi}}_{\mathrm{r}}}
\newcommand{\Pinu}{\overline{\overline{\Pi}}_{\nu}}

\newcommand{\Zn}{\overline{\overline{Z}}_{\nu}}
\newcommand{\Zr}{\overline{\overline{Z}}_{\mathrm{r}}}
\newcommand{\Vn}{\overline{\overline{V}}_{\nu}}
\newcommand{\Vr}{\overline{\overline{V}}_{\mathrm{r}}}

\newcommand{\Gop}{\overline{\overline{\mathcal{G}}}}
\newcommand{\Dop}{\overline{\overline{\mathcal{D}}}}
\newcommand{\YY}{\mb{Y}}

\newcommand{\Jb}{\mb{J}}
\newcommand{\Hb}{\mb{H}}
\newcommand{\gb}{\mb{g}}

\newcommand{\eps}{\varepsilon}
\newcommand{\bnu}{\boldsymbol{\nu}}
\newcommand{\br}{\mathbf{r}}
\newcommand{\bE}{\mathbf{E}}
\newcommand{\bp}{\mathbf{p}}
\newcommand{\bD}{\mathbf{D}}
\newcommand{\bG}{\mb{G}}
\newcommand{\bI}{\mb{I}}
\newcommand{\bT}{\mb{T}}
\newcommand{\bU}{\mb{U}}
\newcommand{\bC}{\mb{C}}
\newcommand{\bX}{\mb{X}}
\newcommand{\bQ}{\mb{Q}}
\newcommand{\bq}{\mb{q}}
\newcommand{\bpm}{\mb{p}}
\newcommand{\bA}{\mathbf{A}}

\newcommand{\bF}{\mathbf{F}}
\newcommand{\bt}{\mathbf{t}}
\newcommand{\mt}{\tilde m}

\title{\vspace{-1.0cm}\bfseries A normal-vector formulation\\[2pt]
of the invariant-imbedding T-matrix method}
\author{Lei Bi$^{1,*}$ \quad Shengbin Zhao$^{1}$\\[3pt]
{\small $^{1}$School of Earth Sciences, Zhejiang University, Hangzhou 310027, China}\\[2pt]
{\small $^{*}$e-mail: bilei@zju.edu.cn}}
\date{December 22, 2026}
\hypersetup{pdftitle={A normal-vector formulation of the
invariant-imbedding T-matrix method},
pdfauthor={Lei Bi, Shengbin Zhao}}

\begin{document}
\maketitle

\begin{abstract}
\frenchspacing\noindent Strongly refracting, highly elongated or complex particles large compared with the wavelength
are the hardest cases for the invariant-imbedding T-matrix method. Its recursion uses a radial
effective field that jumps across an inclined interface; a truncated spherical-harmonic expansion
of it converges only algebraically, and raising the truncation order eventually makes the recursion
numerically unstable. We derive a normal-vector version of the recursion in the shell-adapted
basis. The reformulated equation is equivalent to the radial one, but its unknown field is
continuous across every smooth interface where the normal vector is single-valued, so it is more
accurate at a given truncation order. Complete T-matrix
calculations for prolate spheroids with size parameters as large as 400 are compared with the
extended boundary condition, separation-of-variables and asymptotic geometric-optics references and with the radial
formulation. The normal-vector results reproduce the exact references where the radial
formulation departs, at a lower or comparable truncation order; for a snow aggregate at 35.5\,GHz and an ice lollipop at 2.7\,GHz,
the results follow the discrete-dipole values.
\end{abstract}

\vspace{0.3cm}

\section{Introduction}
\label{sec:intro}

Scattering by a particle that is not a sphere is the general case, not the exception. Mineral
dust, ice crystals, soot aggregates and sea salt fill the atmosphere. Interstellar and
interplanetary grains, regolith and cometary dust pervade the solar system. Blood cells populate
biological media and phytoplankton the ocean, while semiconductor, metallic and dielectric
nanostructures make up photonic devices \cite{mishchenko2002,mishchenko2000}. These communities
share no vocabulary, but they share one problem: a finite body whose boundary is not a
coordinate surface of a separable system (a sphere, spheroid or infinite cylinder, for example), whose
refractive index differs from that of its surroundings by an amount that cannot be treated as a
perturbation, and whose size could span many wavelengths. Because the wave equation is unchanged when the particle and the wavelength are scaled
together---a property known as scale invariance \cite{mishchenko2016}---every dimensionless
scattering characteristic of a given morphology is fixed by the complex refractive index and by
the particle size in units of the wavelength alone. A numerical scattering method that fails at
one combination of the two fails for every particle with that combination.

The T-matrix, introduced by Waterman \cite{waterman1965,waterman1971}, is the most compact
description of the electromagnetic response of such a particle. Once it is known, the field
scattered under any illumination follows by matrix--vector multiplication, and orientational
averages become analytic \cite{mishchenko1991}. The invariant-imbedding T-matrix method (IITM)
obtains it from the electromagnetic volume integral equation rather than from a surface integral
equation \cite{johnson1988,bi2013,bi2014,sun2019,doicu2018}. A particle is represented as a stack of spherical
shells, and the T-matrix is built recursively, shell by shell, from the origin outwards. Because
the recursion operates on shells, the method accommodates arbitrary inhomogeneity, internal
inclusions and densely packed aggregates without any change to its structure, and it remains
numerically stable for size parameters at which the extended boundary condition method (EBCM) degrades
\cite{bi2013,bi2014,wielaard1997,kahnert2003,kahnert2013}. The implementation has since been extended to very large size
parameters \cite{bi2014oe}, to super-ellipsoidal and internally mixed particle
models \cite{bi2018oe,lin2018,tang2019}, to biconcave and deformed red blood cells
\cite{bi2013rbc}, to coccoliths and coccolithophores \cite{bi2015coccolith}, and to general
particle shape with internal inhomogeneity and core-shell geometry on a GPU \cite{bi2022,wang2023},
and it underlies a public single-scattering database of aerosol and cloud particles
\cite{bi2026bams}. The alternatives each
carry a restriction that the IITM
does not. Time-domain schemes \cite{yee1966,liu2012pstd} and the discrete dipole approximation
\cite{draine1994,yurkin2011} handle the same geometries at the cost of a mesh or a
dipole count, and both repeat the calculation for every illumination. Surface formulations
\cite{barber1975,doicu2006} require a Green function adapted to the scatterer. Superposition
schemes \cite{mackowski1996,mackowski2011} require non-overlapping circumscribed spheres. The
IITM avoids all three, so the quality of its material discretization determines what it can compute.

The difficulty concentrates at large index contrast and large aspect ratio, and the two push a
discretization in the same direction. A large index contrast concentrates the field singularity at the surface: the tangential
component of the electric field is continuous across a smooth interface, but the normal component
jumps by the ratio of the permittivities, so the jump that the expansion must resolve grows with
the contrast.
A large aspect ratio puts most of that surface far from any coordinate surface. The size
parameter is a third dimension: it enters neither the contrast nor the interface normal, but the
larger the particle, the more unknowns a discretization must carry and the more steps over which
its errors can accumulate, so a departure invisible for a particle one wavelength across may
leave no correct answer for one a hundred wavelengths across.

In the IITM, the shape and the refractive-index distribution are carried by the shell material
matrix $\bU$: one matrix per shell, obtained by projecting a pointwise $3\times3$ material
tensor onto vector spherical harmonics, as in Bi et al.\ \cite{bi2013}. The electric field $\bE$ is
discontinuous across a dielectric interface, and the discontinuity is purely normal: the
tangential components of $\bE$ and the normal component of the electric displacement $\bD$
are continuous. The shell
recursion, however, does not use $\bE$. It uses the radial effective field
$\bF_{\mathrm r}=(\bI+\chi\Pir)\bE$ (with $\chi=\mt^{2}-1$ the susceptibility and
$\Pir=\hat{\br}\hat{\br}^{\mathsf T}$ the projector onto the radial direction), in which the
local singular term of the dyadic Green function is absorbed in the radial direction. That field
is continuous across an interface only when the interface normal $\bnu$ coincides with the radial
direction $\hat{\br}$; for an inclined facet it jumps by $(\Pir-\Pinu)\bp$, with
$\Pinu=\bnu\bnu^{\mathsf T}$ the projector onto the interface normal and $\bp$ the polarization
(Section~\ref{sec:vie}). A truncated spherical-harmonic expansion of a function with a jump
converges only algebraically, and the resulting error in the T-matrix decays slowly and is
shape-dependent.

Planar spectral-domain methods met the same pathology and traced it to the factorization of a
product of discontinuous functions \cite{li1996,lalanne1996,granet1996}. Their remedy was to
reformulate the problem in terms of a normal-vector field, in which the continuous normal
displacement is the unknown \cite{li1996,vanbeurden2017}. In the planar case that remedy is easy to carry out, because the field is stored at the grid
points and the normal-vector substitution is applied pointwise; no correction is needed. In the
IITM the field is expanded in vector spherical harmonics on each shell, and the substitution is
a local operation in real space; a compensation term is therefore required
(Section~\ref{sec:comp}).

A concurrent study, posted while this manuscript was being prepared, arrives at the same
diagnosis and proposes an interface-consistent IITM (IC-IITM) whose continuous-field
reconstruction (CFR-IITM) uses the same continuous unknown \cite{weng2026}. There the composite field
$(\bI-\Pinu)\bE+\Pinu\bD/\eps_{0}=\bE+\Pinu\bp$ is reconstructed on each shell, or a
normal-vector constitutive matrix is applied through the inverse rule of Fourier factorization
(FNF-IITM); the shell integral is evaluated with an interface-conforming spherical harmonic
transform, the radial recursion is recast as a matrix Riccati differential equation and
integrated with a fourth-order Runge--Kutta or DOP853 scheme, and five error bounds for the
three formulations are proved. Their numerical evidence is on
electrically small particles: a
prolate spheroid (size parameter $ka=1.5$, aspect ratio $1.25$, relative permittivity $8$)
up to maximum degree $N_{\max}=512$ against a quadruple-precision EBCM solution, and a lossy
triaxial ellipsoid with $ka=0.75$, $kb=1.0$, $kc=1.5$ and $\eps=4+1.5\ii$. The route taken here differs in two respects. The normal field is introduced
in the volume integral equation itself, where splitting the Green dyadic along $\bnu$ produces
an explicit compensation operator; the shell recursion of Bi et al.\ \cite{bi2013} then carries
over with a single matrix replaced, $\bU\to\bX_{M}=\bU(\bI_{M}-\bC_{M})^{-1}$, so the
shell-by-shell iteration, its quadrature and its radial stepping are unchanged, and on a shell
over which the permittivity is uniform that replacement is an identity
(Section~\ref{sec:derivation}). In addition, reciprocity is not automatic in $\bX_{M}$: the
normal-vector matrix acquires a non-reciprocal part on a shell that crosses an interface, so it
is projected onto the reciprocal subspace at every finite order (Section~\ref{sec:disc}). Our
numerical evidence is at large size parameters against independent solvers: spheroids of aspect
ratios 3 and 10 with size parameters as large as $kc=400$, a
snow aggregate at 35.5\,GHz and an ice lollipop at 2.7\,GHz.

The remainder of the paper is organized as follows.
Section~\ref{sec:derivation} gives the derivation, from the volume integral equation to the
iterative formula for the T-matrix, and checks its algebra numerically;
Section~\ref{sec:results} validates the efficiencies against the
EBCM and separation-of-variables method (SVM) results, and compares full T-matrix calculations for prolate spheroids, a snow
aggregate and an ice lollipop with reference solutions; and
Section~\ref{sec:discussion} discusses what the reformulation does and does not change.
A preprint version of this work is available at arXiv:2612.27435 \cite{bi2026preprint}.

\section{Theory and formulation}
\label{sec:derivation}

\noindent This section is self-contained. Its derivation follows Appendix~A of Bi et al.\ \cite{bi2013}
and keeps the notation of that paper; where an equation below matches one there, the number in
Ref.~\cite{bi2013} is also given, so the two derivations can be compared step by step.

\subsection{Field equation and the local term}
\label{sec:vie}

With a time dependence $\exp(-\ii\omega t)$ and a non-magnetic background of unit relative
permittivity, the electric field inside a scatterer of volume $V$ satisfies the volume integral
equation \cite{bi2013}
\begin{equation}
\bE(\br)=\bE^{\mathrm{inc}}(\br)
+k^{2}\int_{V}\dd^{3}r'\;\chi(\br')\,\bG(\br,\br')\cdot\bE(\br'),
\qquad \chi(\br)=\mt^{2}(\br)-1,
\label{eq:vie}
\end{equation}
where $k=\omega/c_{0}=2\pi/\lambda$ is the wavenumber in the background, here vacuum, and
$\mt$ is the complex refractive index relative to the background. The dyadic Green
function is
\begin{equation}
\bG(\br,\br')=\left(\bI+\frac{1}{k^{2}}\bm{\nabla}\bm{\nabla}\right)
\frac{\exp(\ii kR)}{4\pi R},\qquad R=|\br-\br'| .
\label{eq:green}
\end{equation}
Writing $R=R\hat{\mathbf R}$, the explicit form is
\begin{equation}
\bG(\br,\br')=\frac{\ee^{\ii kR}}{4\pi R}
\left[\left(\bI-\hat{\mathbf R}\hat{\mathbf R}^{\mathsf T}\right)
-\frac{1-\ii kR}{(kR)^{2}}\left(\bI-3\hat{\mathbf R}\hat{\mathbf R}^{\mathsf T}\right)\right].
\label{eq:greenexplicit}
\end{equation}

The $1/R^{3}$ term of Eq.~\eqref{eq:greenexplicit} is not integrable. Its distributional
content is a principal value plus a delta contribution, and the delta contribution is the
depolarization field of the local geometry. At a smooth interface the local geometry is a thin
slab whose normal is $\bnu$: the depolarization tensor of a slab is the rank-one projector
$\Pinu\equiv\bnu\bnu^{\mathsf T}$, not $\tfrac13\bI$ (sphere) and not
$\Pir\equiv\hat{\br}\hat{\br}^{\mathsf T}$ (spherical shell). Accordingly we separate
\begin{equation}
k^{2}\bG(\br,\br')=\Gop_{\nu}(\br,\br')-\bnu(\br)\bnu^{\mathsf T}(\br)\,\delta(\br-\br'),
\label{eq:split}
\end{equation}
where $\Gop_{\nu}$ is a principal-value kernel, and Eq.~\eqref{eq:vie} reads
\begin{equation}
\bE(\br)=\bE^{\mathrm{inc}}(\br)
+\int_{V}\dd^{3}r'\;\Gop_{\nu}(\br,\br')\cdot\bp(\br')
-\bnu(\br)\bnu^{\mathsf T}(\br)\,\bp(\br),
\qquad \bp=\chi\bE .
\label{eq:Esplit}
\end{equation}
For a spherical layer $\bnu=\hat{\br}$ this is the separation of Ref.~\cite{bi2013}; the
bracket of its Eq.~(43) misprints the sign of the delta term $\Pir/k^{2}\,\delta$,
its Eq.~(44) being the one consistent with Eq.~\eqref{eq:split}.

Define the normal auxiliary field by moving the local term to the left,
\begin{equation}
\begin{aligned}
\bF_{\nu}(\br)&\equiv\bE(\br)+\bnu(\br)\bnu^{\mathsf T}(\br)\,\bp(\br)
=\bE(\br)+\big[\bnu(\br)\cdot\bp(\br)\big]\bnu(\br)\\
&=\big(\bI+\chi\Pinu\big)\bE .
\end{aligned}
\label{eq:Fnu}
\end{equation}
Its second form shows the construction: the component of $\bE$ along $\bnu$ is replaced by
the corresponding component of $\bD/\eps_{0}$, because
\begin{equation}
\bF_{\nu}\cdot\bnu=\bE\cdot\bnu+\chi\,\bE\cdot\bnu
=\mt^{2}\,\bE\cdot\bnu=\frac{\bD\cdot\bnu}{\eps_{0}}.
\label{eq:Fnunu}
\end{equation}
Let $\bt$ be any vector tangent to the interface, so that $\bt\cdot\bnu=0$. Taking the scalar
product of Eq.~\eqref{eq:Fnu} with $\bt$ removes its second term,
\begin{equation}
\bF_{\nu}\cdot\bt=\bE\cdot\bt+\big(\bt\cdot\bnu\big)\big(\bnu\cdot\bp\big)=\bE\cdot\bt,
\label{eq:Fnut}
\end{equation}
and the two components transverse to $\bnu$ are therefore those of $\bE$. Hence $\bF_{\nu}$ is
continuous across every smooth interface on which $\bnu$ is single-valued. From
Eqs.~\eqref{eq:Esplit} and~\eqref{eq:Fnu},
\begin{equation}
\bF_{\nu}(\br)=\bE^{\mathrm{inc}}(\br)+\int_{V}\dd^{3}r'\;\Gop_{\nu}(\br,\br')\cdot\bp(\br').
\label{eq:Fnueq}
\end{equation}

The radial effective field used in the shell recursion is defined in the same way, with
$\Pir$ in place of $\Pinu$,
\begin{equation}
\bF_{\mathrm r}\equiv\bE+\Pir\bp=\big(\bI+\chi\Pir\big)\bE,
\label{eq:Fr}
\end{equation}
and the shell-adapted equation for it follows from Eq.~\eqref{eq:Esplit} by moving $\Pir\bp$
to the left.

The continuity used above is the standard interface condition: across a smooth interface the
tangential components of $\bE$ and the normal component of $\bD/\eps_{0}$ are continuous. By
Eq.~\eqref{eq:Fnu} these are exactly the tangential and normal components of $\bF_{\nu}$, so
$\bF_{\nu}$ is continuous across every smooth interface on which $\bnu$ is single-valued. The
radial field $\bF_{\mathrm r}$ of Eq.~\eqref{eq:Fr} is not:
$\bF_{\nu}-\bF_{\mathrm r}=(\Pinu-\Pir)\bp$, and $\bp=\chi\bE$ itself jumps at the
interface because $\chi$ vanishes outside. This difference therefore jumps as well, except
where the interface is a sphere, so $\bF_{\mathrm r}$ cannot be continuous there. Both formulations
start from the same Eq.~\eqref{eq:vie}; up to this point their only difference is the choice
of auxiliary field, $\bF_{\nu}$ or $\bF_{\mathrm r}$.

\subsection{The material tensor of the normal auxiliary field}
\label{sec:material}

\begin{figure}[!t]
\centering
\includegraphics[width=\textwidth]{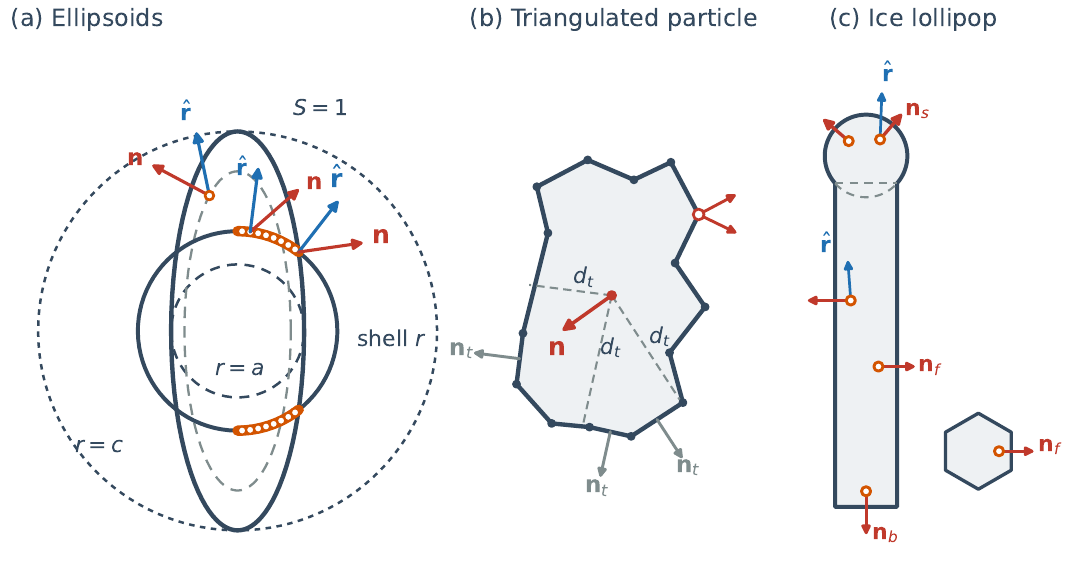}
\caption{\textbf{Choice of the Cartesian normal field at the quadrature nodes.}
(a) Ellipsoids: the analytic-gradient normal $\mathbf n\propto(x/a^{2},y/b^{2},z/c^{2})$
of the ellipsoid $S=1$, evaluated at the polar quadrature nodes (orange) on the caps
$|\mu|\ge\mu_{e}$ of a shell of radius $r$, where $\chi\ne0$; the recursion runs from $r=a$ to
$r=c$, and the dashed curve is the level surface $S=s_0$ through an interior node
(open circle), where the gradient normal $\mathbf n$ and the radial direction
$\hat{\mathbf r}$ are not parallel.
(b) Triangulated particle: the facet normals $\mathbf n_{t}$ are averaged with inverse-square
weights $w_{t}\propto d_{t}^{-2}$ (three of the eight facets used are shown); at a true edge (open circle) the adjacent facet normals differ
and $\mathbf n$ is not single-valued.
(c) Ice lollipop, a sphere joined to a hexagonal prism (meridional section): inside the
sphere the normal $\mathbf n_s$ points from the sphere centre to the field point, and inside
the prism it is the outward unit normal of the nearest lateral face $\mathbf n_f$ or end
face $\mathbf n_b$ (inset: hexagonal cross-section); in the overlap the sphere takes
priority, and the dashed arcs mark the junction of the two components; the unit vector
$\hat{\mathbf r}$ is the position vector from the origin at
the centre of the prism base. At the surface of either component $\mathbf n$ coincides with
the surface normal.}
\label{fig:normal}
\end{figure}

Since $\Pir$ and $\Pinu$ are rank-one projectors, the inverses of $\bI+\chi\Pir$ and
$\bI+\chi\Pinu$ are available in closed form: for
$\overline{\overline{\Pi}}=\mathbf a\mathbf a^{\mathsf T}$ with $|\mathbf a|=1$,
\begin{equation}
\big(\bI+\chi\overline{\overline{\Pi}}\big)\Big(\bI-\frac{\chi}{\eps}\overline{\overline{\Pi}}\Big)
=\bI+\overline{\overline{\Pi}}\Big(\chi-\frac{\chi}{\eps}-\frac{\chi^{2}}{\eps}\Big)=\bI,
\qquad \eps=1+\chi,
\label{eq:invcheck}
\end{equation}
so that
\begin{equation}
\Zr\equiv\big(\bI+\chi\Pir\big)^{-1}=\bI-\frac{\chi}{\eps}\Pir,
\qquad
\Vr\equiv\chi\Zr=\chi\bI-\frac{\chi^{2}}{\eps}\Pir
\label{eq:Zr}
\end{equation}
in the radial scheme, and
\begin{equation}
\Zn\equiv\big(\bI+\chi\Pinu\big)^{-1}
=\bI-\frac{\chi}{\eps}\Pinu,
\qquad
\Vn\equiv\chi\Zn=\chi\bI-\frac{\chi^{2}}{\mt^{2}}\,\Pinu
\label{eq:Vnu}
\end{equation}
for the normal auxiliary field. By Eq.~\eqref{eq:Fnu},
$\bF_{\nu}=\big(\bI+\chi\Pinu\big)\bE$ and hence $\bE=\Zn\bF_{\nu}$. Substituting this in
$\bp=\chi\bE$ gives $\bp=\Vn\bF_{\nu}$; the same step with Eq.~\eqref{eq:Fr} gives
$\bp=\Vr\bF_{\mathrm r}$, so that $\bp=\Vr\bF_{\mathrm r}=\Vn\bF_{\nu}$. The two schemes share
the same source $\bp$ and differ only in the auxiliary field and its material tensor,
$\Vr$ in the radial scheme and $\Vn$ in the normal scheme. In components,
with $a,b\in\{\theta,\varphi,\mathrm r\}$,
\begin{equation}
(\Vn)_{ab}=\chi\,\delta_{ab}-\frac{\chi^{2}}{\mt^{2}}\,\nu_{a}\nu_{b},
\qquad
\nu_{a}\nu_{b}=
\begin{pmatrix}
\nu_{\theta}\nu_{\theta} & \nu_{\theta}\nu_{\varphi} & \nu_{\theta}\nu_{\mathrm r}\\
\nu_{\varphi}\nu_{\theta} & \nu_{\varphi}\nu_{\varphi} & \nu_{\varphi}\nu_{\mathrm r}\\
\nu_{\mathrm r}\nu_{\theta} & \nu_{\mathrm r}\nu_{\varphi} & \nu_{\mathrm r}\nu_{\mathrm r}
\end{pmatrix},
\label{eq:Vnucomp}
\end{equation}
where the components of a Cartesian normal $\mathbf n=(n_{x},n_{y},n_{z})$ in the spherical
basis are
\begin{equation}
\begin{aligned}
\nu_{\theta}&=n_{x}\cos\theta\cos\varphi+n_{y}\cos\theta\sin\varphi-n_{z}\sin\theta,\\
\nu_{\varphi}&=-n_{x}\sin\varphi+n_{y}\cos\varphi,\\
\nu_{\mathrm r}&=n_{x}\sin\theta\cos\varphi+n_{y}\sin\theta\sin\varphi+n_{z}\cos\theta .
\end{aligned}
\label{eq:nucomp}
\end{equation}

The Cartesian normal of Eq.~\eqref{eq:nucomp} is fixed by the particle geometry and is evaluated
at every angular quadrature node of each shell where $\chi\ne0$. For a smooth shape such as a
spheroid or a triaxial ellipsoid with semiaxes $(a,b,c)$, take
$S(\br)=x^{2}/a^{2}+y^{2}/b^{2}+z^{2}/c^{2}$; then
$\mathbf n=\bm{\nabla}S/|\bm{\nabla}S|\propto(x/a^{2},y/b^{2},z/c^{2})$, which extends the
surface normal smoothly into the interior where $\bF_{\nu}$ is defined. For the spheroids of
Section~\ref{sec:res_spheroid} the semiaxes are $(a,a,c)$ with $c=\xi a$, where $\xi>1$ is the aspect ratio; the
shell recursion therefore starts at the inscribed sphere $r=a$ and ends at $r=c$, and
a shell of radius $r$ meets the particle only on the two polar caps $|\mu|\ge\mu_{e}$, where
$\mu=\cos\theta$ and $\mu_{e}^{2}=[1-(a/r)^{2}]/[1-(a/c)^{2}]$. At a node on those caps the gradient has cylindrical
components $(n_{\rho},n_{z})\propto((c/a)^{2}\sin\theta,\mu)$, normalized to unit length, so
Eq.~\eqref{eq:nucomp} reduces to $\nu_{\theta}=n_{\rho}\mu-n_{z}\sin\theta$,
$\nu_{\varphi}=0$, $\nu_{\mathrm r}=n_{\rho}\sin\theta+n_{z}\mu$. This analytic-gradient normal field is the one used in the spheroid
calculations of the normal-vector formulation. For a triangulated
particle the boundary facets supply the outward unit normals $\mathbf n_{t}$, and at an interior
point $\mathbf n=\sum_{t}w_{t}\mathbf n_{t}/\bigl|\sum_{t}w_{t}\mathbf n_{t}\bigr|$ with
inverse-square weights $w_{t}\propto d_{t}^{-2}$ in the distances $d_{t}$ to the $T$ nearest
facets ($T=8$ in the calculations; the nearest-facet normal is used if the average vanishes); at a true edge $\bnu$ is not
single-valued, as assumed in Section~\ref{sec:vie}. The snow aggregate of
Section~\ref{sec:res_complex} is represented in this way: the surface of each of its 106
hexagonal columns is triangulated, and this is the scheme adopted for it. For the ice lollipop of
Section~\ref{sec:res_complex}, a sphere joined to a hexagonal prism, the normal is
assembled piecewise from the two analytic components (Figure~\ref{fig:normal}c). Inside
the sphere it points from the sphere centre $\br_{c}$ to the field point,
$\mathbf n=\mathbf n_s=(\br-\br_{c})/|\br-\br_{c}|$, which is the surface normal at the
spherical boundary; in the part of the prism outside the sphere it is the outward unit
normal of the nearest of the eight prism faces, six lateral ($\mathbf n_f$) and two end
faces ($\mathbf n_b$). Where the sphere and
the prism overlap the sphere takes priority, so that the union carries a single normal at
every point; the normal is discontinuous on the surface where the nearest prism face
changes. Figure~\ref{fig:normal} illustrates the three normal fields.

Setting $\bnu=\hat{\br}$ in Eq.~\eqref{eq:Vnu} gives
\begin{equation}
\Zn\big|_{\bnu=\hat{\br}}=\hat{\boldsymbol\theta}\hat{\boldsymbol\theta}^{\mathsf T}
+\hat{\boldsymbol\varphi}\hat{\boldsymbol\varphi}^{\mathsf T}
+\frac{1}{\mt^{2}}\,\hat{\br}\hat{\br}^{\mathsf T},
\label{eq:radialZ}
\end{equation}
which is Eq.~(45) of Ref.~\cite{bi2013}. Since $\bnu$ is real,
$\bnu\bnu^{\mathsf T}$ is real symmetric, and since $\chi$ may be complex, both terms of
Eq.~\eqref{eq:Vnu} are symmetric under transpose but not Hermitian: $\Vn^{\mathsf T}=\Vn$,
whereas $\Vn^{\dagger}\neq\Vn$. The reciprocity check of Section~\ref{sec:disc} uses this
transpose symmetry, not Hermitian symmetry.

\subsection{The shell kernel and the compensation term}
\label{sec:comp}

The T-matrix recursion of Ref.~\cite{bi2013} is built on the shell-adapted kernel
$\Gop_{\mathrm r}$:
\begin{align}
k^{2}\bG(\br,\br')&=k^{2}\Gop_{\mathrm r}(\br,\br')-\hat{\br}\hat{\br}^{\mathsf T}\,\delta(\br-\br'),
\label{eq:Grsplit}\\
\Gop_{\mathrm r}(\br,\br')&\equiv \bG(\br,\br')+\frac{1}{k^{2}}\,\hat{\br}\hat{\br}^{\mathsf T}\,\delta(\br-\br'),
\label{eq:Gr}
\end{align}
Eq.~\eqref{eq:Grsplit} has the form of Eq.~\eqref{eq:split} with $k^{2}\Gop_{\mathrm r}$ in
place of $\Gop_{\nu}$. The $k^{2}$ in Eq.~\eqref{eq:Grsplit} comes from the definitions:
Eq.~\eqref{eq:Gr} is $\Gop_{\mathrm r}=\bG+\Pir\,\delta/k^{2}$, while Eq.~\eqref{eq:split}
rearranges to $\Gop_{\nu}=k^{2}\bG+\bnu\bnu^{\mathsf T}\delta$. Hence
$\Gop_{\nu}=k^{2}\Gop_{\mathrm r}$ when $\bnu=\hat{\br}$. Subtracting
Eq.~\eqref{eq:Grsplit} from Eq.~\eqref{eq:split},
\begin{equation}
\Gop_{\nu}(\br,\br')=k^{2}\Gop_{\mathrm r}(\br,\br')
+\big[\bnu\bnu^{\mathsf T}-\hat{\br}\hat{\br}^{\mathsf T}\big](\br)\,\delta(\br-\br'),
\label{eq:Gdiff}
\end{equation}
and Eq.~\eqref{eq:Fnueq} becomes
\begin{equation}
\bF_{\nu}(\br)=\bE^{\mathrm{inc}}(\br)
+k^{2}\int_{V}\dd^{3}r'\;\Gop_{\mathrm r}(\br,\br')\cdot\bp(\br')
+\big[\bnu\bnu^{\mathsf T}-\hat{\br}\hat{\br}^{\mathsf T}\big](\br)\,\bp(\br).
\label{eq:Fnudiff}
\end{equation}
The last term is local, multiplicative and traceless:
$\operatorname{tr}(\bnu\bnu^{\mathsf T}-\hat{\br}\hat{\br}^{\mathsf T})=0$. It is not zero
because $\bnu\neq\hat{\br}$ on an inclined facet, and it is the only obstacle to reusing the
recursion.

Substituting $\bp=\Vn\bF_{\nu}$ from Eq.~\eqref{eq:Vnu} into Eq.~\eqref{eq:Fnudiff} turns it
into an equation for $\bF_{\nu}$,
\begin{equation}
\big(\bI-\Dop\Vn\big)\bF_{\nu}=\bE^{\mathrm{inc}}+k^{2}\Gop_{\mathrm r}\Vn\bF_{\nu},
\qquad
\Dop\equiv\bnu\bnu^{\mathsf T}-\hat{\br}\hat{\br}^{\mathsf T}.
\label{eq:Fcomp}
\end{equation}
For $\bnu=\hat{\br}$ the compensation vanishes ($\Dop=0$, $\Vn=\Vr$,
$\bF_{\nu}=\bF_{\mathrm r}$) and Eq.~\eqref{eq:Fcomp} reduces to the radial field equation
$\bF_{\mathrm r}=\bE^{\mathrm{inc}}+k^{2}\Gop_{\mathrm r}\Vr\bF_{\mathrm r}$.

For any $\bnu$, we have the following identity
\begin{equation}
\Vn\big(\bI-\Dop\Vn\big)^{-1}=\Vr .
\label{eq:identity}
\end{equation}

To prove Eq.~\eqref{eq:identity}, we expand the product,
\begin{equation}
\begin{aligned}
\bI-\Dop\Vn
&=\bI-\big[\bnu\bnu^{\mathsf T}-\hat{\br}\hat{\br}^{\mathsf T}\big]
\left(\chi\bI-\frac{\chi^{2}}{\mt^{2}}\,\bnu\bnu^{\mathsf T}\right)\\[2pt]
&=\bI+\chi\,\hat{\br}\hat{\br}^{\mathsf T}
-\frac{\chi}{\mt^{2}}\,\bnu\bnu^{\mathsf T}
-\frac{\chi^{2}}{\mt^{2}}\,(\bnu\cdot\hat{\br})\,\hat{\br}\bnu^{\mathsf T},
\end{aligned}
\label{eq:IminusDV}
\end{equation}
where $\bnu\bnu^{\mathsf T}\bnu\bnu^{\mathsf T}=\bnu\bnu^{\mathsf T}$ and
$\hat{\br}\hat{\br}^{\mathsf T}\bnu\bnu^{\mathsf T}=(\bnu\cdot\hat{\br})\,\hat{\br}\bnu^{\mathsf T}$
have been used, and where the coefficient of $\bnu\bnu^{\mathsf T}$ is
$-\chi+\chi^{2}/\mt^{2}=-\chi/\mt^{2}$ because $\mt^{2}=1+\chi$. Substituting
Eq.~\eqref{eq:invcheck} (with $\eps=\mt^{2}$) into
$\big(\bI+\chi\hat{\br}\hat{\br}^{\mathsf T}\big)\big(\bI+\chi\bnu\bnu^{\mathsf T}\big)^{-1}$
and expanding the product gives
\begin{equation}
\begin{aligned}
\big(\bI+\chi\hat{\br}\hat{\br}^{\mathsf T}\big)\big(\bI+\chi\bnu\bnu^{\mathsf T}\big)^{-1}
&=\big(\bI+\chi\hat{\br}\hat{\br}^{\mathsf T}\big)
\Big(\bI-\frac{\chi}{\mt^{2}}\,\bnu\bnu^{\mathsf T}\Big)\\[2pt]
&=\bI+\chi\hat{\br}\hat{\br}^{\mathsf T}
-\frac{\chi}{\mt^{2}}\,\bnu\bnu^{\mathsf T}
-\frac{\chi^{2}}{\mt^{2}}\,(\bnu\cdot\hat{\br})\,\hat{\br}\bnu^{\mathsf T},
\end{aligned}
\label{eq:same}
\end{equation}
so the two right-hand sides of Eqs.~\eqref{eq:IminusDV} and~\eqref{eq:same} coincide term by
term. Therefore
\begin{equation}
\begin{aligned}
\big(\bI-\Dop\Vn\big)^{-1}
&=\Big[\big(\bI+\chi\hat{\br}\hat{\br}^{\mathsf T}\big)
\big(\bI+\chi\bnu\bnu^{\mathsf T}\big)^{-1}\Big]^{-1}\\[2pt]
&=\big(\bI+\chi\bnu\bnu^{\mathsf T}\big)\big(\bI+\chi\hat{\br}\hat{\br}^{\mathsf T}\big)^{-1}\\[2pt]
&=\bI+\chi\bnu\bnu^{\mathsf T}
-\frac{\chi}{\mt^{2}}\,\hat{\br}\hat{\br}^{\mathsf T}
-\frac{\chi^{2}}{\mt^{2}}\,(\bnu\cdot\hat{\br})\,\bnu\hat{\br}^{\mathsf T},
\end{aligned}
\label{eq:invexplicit}
\end{equation}
in which the cross term is the transpose of the one in Eq.~\eqref{eq:IminusDV}, as it must be.

When Eq.~\eqref{eq:invexplicit} is multiplied on the left by
$\Vn=\chi(\bI+\chi\bnu\bnu^{\mathsf T})^{-1}$, the two factors
$\big(\bI+\chi\bnu\bnu^{\mathsf T}\big)$ cancel and
\begin{equation}
\Vn\big(\bI-\Dop\Vn\big)^{-1}
=\chi\big(\bI+\chi\hat{\br}\hat{\br}^{\mathsf T}\big)^{-1}
=\chi\bI-\frac{\chi^{2}}{\mt^{2}}\hat{\br}\hat{\br}^{\mathsf T}
=\Vr .
\label{eq:equiv}
\end{equation}
The last two equalities are Eq.~\eqref{eq:Zr} with $\eps=\mt^{2}$:
$\Zr=\big(\bI+\chi\Pir\big)^{-1}$ and
$\Vr=\chi\Zr=\chi\bI-\chi^{2}\Pir/\mt^{2}$, the rank-one inverse being supplied by
Eq.~\eqref{eq:invcheck}. This proves Eq.~\eqref{eq:identity}.

Equation~\eqref{eq:identity} is the whole content of the reformulation (as shown in
Section~\ref{sec:disc}). Multiplying Eq.~\eqref{eq:Fcomp} on the left by $\big(\bI-\Dop\Vn\big)^{-1}$ and substituting
the result into $\bp=\Vn\bF_{\nu}$ gives
\begin{equation}
\begin{aligned}
\bp=\Vn\bF_{\nu}&=\Vn\big(\bI-\Dop\Vn\big)^{-1}
\big(\bE^{\mathrm{inc}}+k^{2}\Gop_{\mathrm r}\bp\big)\\[2pt]
&=\Vr\big(\bE^{\mathrm{inc}}+k^{2}\Gop_{\mathrm r}\bp\big)\\[2pt]
&=\Vr\bE^{\mathrm{inc}}+k^{2}\Vr\Gop_{\mathrm r}\bp,
\end{aligned}
\label{eq:radialeq}
\end{equation}
which is the equation the radial scheme solves. Multiplying it by
$\Vr^{-1}=(\bI+\chi\Pir)/\chi$ and using $\bp=\Vr\bF_{\mathrm r}$ returns the radial field
equation $\bF_{\mathrm r}=\bE^{\mathrm{inc}}+k^{2}\Gop_{\mathrm r}\Vr\bF_{\mathrm r}$ given
after Eq.~\eqref{eq:Fcomp}, which is Eq.~(44) of Ref.~\cite{bi2013}. No approximation has been
made: the reformulation is exact for any $\bnu$, at every point.

\subsection{Expansion in vector spherical harmonics}
\label{sec:basis}

The angular variables are expanded in vector spherical harmonics. Collecting the two transverse
multipoles and the radial one in the $3\times3$ matrix
\begin{equation}
\YY_{mn}(\theta,\varphi)=
\begin{pmatrix}
\ii a_{n}\pi_{mn}(\theta) & a_{n}\tau_{mn}(\theta) & 0\\[3pt]
-a_{n}\tau_{mn}(\theta) & \ii a_{n}\pi_{mn}(\theta) & 0\\[3pt]
0 & 0 & b_{n}\,d^{\,n}_{0m}(\theta)
\end{pmatrix}
\ee^{\ii m\varphi},
\label{eq:basis}
\end{equation}
with $\pi_{mn}=m d^{\,n}_{0m}/\sin\theta$, $\tau_{mn}=\dd d^{\,n}_{0m}/\dd\theta$, and
\[
a_{n}=(-1)^m\sqrt{\frac{2n+1}{4\pi n(n+1)}},\qquad b_{n}=a_{n}\sqrt{n(n+1)}.
\]
This is Eq.~(3) of
Ref.~\cite{bi2013} with the radial component placed last, and the columns are orthonormal with
respect to the angular inner product
\begin{equation}
\langle \mathbf{u},\mathbf{v}\rangle
=\int_{4\pi}\dd\Omega\;\mathbf{u}^{\dagger}\mathbf{v}.
\label{eq:inner}
\end{equation}
The first two columns of $\YY_{mn}$ are the transverse multipoles and the third is the radial
one, $\hat{\br}$ times a scalar spherical harmonic. The incident and scattered fields, truncated at the maximum degree $N_{\max}$, read
\begin{equation}
\bE^{\mathrm{inc}}(\br)=\sum_{n=1}^{N_{\max}}\sum_{m=-n}^{n}
\YY_{mn}(\theta,\varphi)\,\Jb_{n}(r)\begin{pmatrix}a_{mn}\\ b_{mn}\end{pmatrix},
\qquad
\bE^{\mathrm{sca}}(\br)=\sum_{n=1}^{N_{\max}}\sum_{m=-n}^{n}
\YY_{mn}(\theta,\varphi)\,\Hb_{n}(r)\begin{pmatrix}p_{mn}\\ q_{mn}\end{pmatrix},
\label{eq:expansions}
\end{equation}
with the $3\times2$ radial matrices of the Riccati--Bessel and Riccati--Hankel functions
\begin{equation}
\Jb_{n}(r)=
\begin{pmatrix}
j_{n}(kr) & 0\\[2pt]
0 & \frac{1}{kr}\frac{\dd}{\dd(kr)}\big[kr j_{n}(kr)\big]\\[4pt]
0 & \frac{\sqrt{n(n+1)}}{kr}\,j_{n}(kr)
\end{pmatrix},
\qquad
\Hb_{n}(r)=
\begin{pmatrix}
h_{n}^{(1)}(kr) & 0\\[2pt]
0 & \frac{1}{kr}\frac{\dd}{\dd(kr)}\big[kr h_{n}^{(1)}(kr)\big]\\[4pt]
0 & \frac{\sqrt{n(n+1)}}{kr}\,h_{n}^{(1)}(kr)
\end{pmatrix},
\label{eq:JnHn}
\end{equation}
where $j_{n}$ and $h_{n}^{(1)}$ are the spherical Bessel and Hankel functions of the first
kind; the matrices are Eqs.~(6a) and (6b) of Ref.~\cite{bi2013}. The shell-adapted Green function is block diagonal,
\begin{equation}
\Gop_{\mathrm r}(\br,\br')=\sum_{n=1}^{\infty}\sum_{m=-n}^{n}
\YY_{mn}(\theta,\varphi)\,\gb_{n}(r,r')\,\YY_{mn}^{\dagger}(\theta',\varphi'),
\label{eq:gmatrix}
\end{equation}
with the $3\times3$ radial block $\gb_{n}$ of Eq.~(25) of Ref.~\cite{bi2013}:
\begin{equation}
\gb_{n}(r,r')=
\begin{cases}
\ii k\,\Hb_{n}(r)\Jb_{n}^{\mathsf T}(r'), & r>r',\\[3pt]
\dfrac{\ii k}{2}\Big[\Hb_{n}(r)\Jb_{n}^{\mathsf T}(r')+\Jb_{n}(r)\Hb_{n}^{\mathsf T}(r')\Big], & r=r',\\[6pt]
\ii k\,\Jb_{n}(r)\Hb_{n}^{\mathsf T}(r'), & r<r'.
\end{cases}
\label{eq:gn}
\end{equation}

Because $\Gop_{\mathrm r}$ is the kernel that appears in Eq.~\eqref{eq:Fnudiff}, the field is
written in the shell-adapted form
\begin{equation}
\begin{aligned}
\bF_{\nu}(\br)={}&\sum_{m'n'}\YY_{m'n'}(\theta,\varphi)\,\Jb_{n'}(r)
\begin{pmatrix}a_{m'n'}\\ b_{m'n'}\end{pmatrix}
+\int_{0}^{R}\dd r'\;\sum_{mn}\YY_{mn}(\theta,\varphi)\,\gb_{n}(r,r')\,
\Phi_{mn}(r')\\
&+\big[\bnu\bnu^{\mathsf T}-\hat{\br}\hat{\br}^{\mathsf T}\big](\br)\,\Vn(\br)\,\bF_{\nu}(\br),
\end{aligned}
\label{eq:Feff}
\end{equation}
in which the first line is what the shell kernel propagates, and the second is the local
difference of Eq.~\eqref{eq:Fnudiff}. The amplitude density is defined from the source, or,
with $\bp=\Vn\bF_{\nu}$, from the field,
\begin{equation}
\begin{aligned}
\Phi_{mn}(r)&\equiv k^{2}r^{2}\int_{4\pi}\dd\Omega\;
\YY^{\dagger}_{mn}(\theta,\varphi)\,\bp(r,\theta,\varphi)\\
&=k^{2}r^{2}\int_{4\pi}\dd\Omega\;
\YY^{\dagger}_{mn}(\theta,\varphi)\,\Vn(r,\theta,\varphi)\,\bF_{\nu}(r,\theta,\varphi),
\qquad n\ge1.
\end{aligned}
\label{eq:density}
\end{equation}
The factor $k^{2}r'^{2}$ of the source integral sits in $\Phi$ and not in the radial integral,
which is why Eq.~\eqref{eq:Feff} carries neither.

Two matrices follow from Eqs.~\eqref{eq:Feff}--\eqref{eq:density}: the material matrix, from
the field form of Eq.~\eqref{eq:density}, and the projection of the local term.
\begin{equation}
\bU_{mn,m'n'}(r)\equiv k^{2}r^{2}\int_{4\pi}\dd\Omega\;
\YY^{\dagger}_{mn}(\theta,\varphi)\,\Vn(r,\theta,\varphi)\,
\YY_{m'n'}(\theta,\varphi),
\label{eq:U}
\end{equation}
which is Eq.~(23) of Ref.~\cite{bi2013} with $\chi\Zn$ in place of $\chi\Zr$. In the radial scheme, where $\Vr$ is diagonal in the spherical frame, $\Vr=\operatorname{diag}(\chi,\chi,\chi/\mt^{2})$
(with the components ordered $(\theta,\varphi,\mathrm r)$ here, whereas Ref.~\cite{bi2013}
orders them $(\mathrm r,\theta,\varphi)$), the same integral is the supermatrix
\begin{equation}
\bU^{\mathrm{std}}_{mn,m'n'}(r)
=k^{2}r^{2}\int_{4\pi}\dd\Omega\;
\YY^{\dagger}_{mn}(\Omega)\,
\left(\begin{array}{cc|c}
\eps-1 & 0 & 0\\[2pt]
0 & \eps-1 & 0\\[3pt] \hline\hline
0 & 0 & 1-\eps^{-1}
\end{array}\right)
\YY_{m'n'}(\Omega),
\label{eq:supermatrix}
\end{equation}
in which the double horizontal rule separates the two transverse components from the radial one.
The two blocks carry different local terms because $\Zr$ acts with $1$ on the transverse
components and with $\eps^{-1}$ on the radial one; the normal-vector formulation replaces the
block-diagonal tensor by the full $3\times3$ tensor $\Vn$ of Eq.~\eqref{eq:Vnu}, whose
projection is Eq.~\eqref{eq:U}.

The second matrix is the projection of the local tensor of Eq.~\eqref{eq:Fnudiff}; it carries no
$r^{2}$ or $k^{2}$ because the local term is not integrated over the shell,
\begin{equation}
\bC_{mn,m'n'}(r)\equiv \int_{4\pi}\dd\Omega\;
\YY^{\dagger}_{mn}(\theta,\varphi)\,
\big[\bnu\bnu^{\mathsf T}-\hat{\br}\hat{\br}^{\mathsf T}\big](r)\,
\Vn(r,\theta,\varphi)\,
\YY_{m'n'}(\theta,\varphi).
\label{eq:C}
\end{equation}
The matrix $\bC$ vanishes identically when $\bnu=\hat{\br}$, in which case
Eqs.~\eqref{eq:Fcomp}--\eqref{eq:radialeq} reduce to the 2013 formulation.

For the spheroids, where $\chi\ne0$ only on the caps $|\mu|\ge\mu_{e}$, the angular integrals of
Eqs.~\eqref{eq:U} and~\eqref{eq:C} reduce to two Gauss--Legendre quadratures on
$[-1,-\mu_{e}]$ and $[\mu_{e},1]$, as in Ref.~\cite{bi2013}. For an arbitrary faceted particle,
the intersection of each shell with the boundary is located as in Ref.~\cite{bi2014}.

One asymmetry is worth recording. Since $\Vn$ is
symmetric, $\bU$ is Hermitian for real permittivity; for complex $\eps$, $\bU^{\dagger}$ is the
projection of $\Vn^{\dagger}$. The matrix $\bC$, by contrast, is not Hermitian even for real
permittivity: there the adjoint of Eq.~\eqref{eq:C} is the projection of $\Vn\Dop$ rather than
$\Dop\Vn$, and the two differ by
\begin{equation}
\Dop\Vn-\Vn\Dop=\frac{\chi^{2}}{\mt^{2}}\,(\bnu\cdot\hat{\br})\,
\big(\hat{\br}\bnu^{\mathsf T}-\bnu\hat{\br}^{\mathsf T}\big)\neq0
\label{eq:commutator}
\end{equation}
for every facet that is neither parallel nor perpendicular to $\hat{\br}$. This is the origin of
the antisymmetric part of $\bC_{M}$.

\subsection{Discretization}
\label{sec:disc}

The field equation is discretized by expanding the effective field in the multipole basis of
Eq.~\eqref{eq:basis},
\begin{equation}
\bF_{\nu}=\sum_{m'n'}\YY_{m'n'}(\theta,\varphi)\,f_{m'n'}(r),
\qquad 0\le n'\le M,\quad |m'|\le n',
\label{eq:Fexpand}
\end{equation}
and this expansion must include $n'=0$. At $n'=0$ the two transverse columns of
Eq.~\eqref{eq:basis} vanish and $\YY_{00}$ reduces to the single radial column
$\hat\br/\sqrt{4\pi}$, with $f_{00}$ a scalar. In the local spherical frame
$(\hat\theta,\hat\varphi,\hat\br)$ this column is
\begin{equation}
\hat\br=\begin{pmatrix}0\\0\\1\end{pmatrix},
\qquad
\YY_{00}=\frac{\hat\br}{\sqrt{4\pi}}
=\frac{1}{\sqrt{4\pi}}\begin{pmatrix}0\\0\\1\end{pmatrix}.
\label{eq:Y00}
\end{equation}
Taking the angular inner product of Eq.~\eqref{eq:Fexpand} with $\YY_{00}$ leaves only this
coefficient,
\begin{equation}
\frac{1}{\sqrt{4\pi}}\int_{4\pi}\dd\Omega\;\hat\br\cdot\bF_{\nu}
=\sum_{m'n'}\langle\YY_{00},\YY_{m'n'}\rangle f_{m'n'}(r)=f_{00}(r),
\label{eq:f00}
\end{equation}
because $\langle\YY_{00},\YY_{m'n'}\rangle=0$ for $n'\ge1$ and
$\langle\YY_{00},\YY_{00}\rangle=1$. For the normal-vector field
$\hat\br\cdot\bF_{\nu}=\hat\br\cdot\bE+\nu_{\mathrm r}(\bnu\cdot\bp)$ need not average to zero
when $\bnu$ is inclined or $\eps$ varies over the sphere, whereas for the radial effective field
$\hat\br\cdot\bF_{\mathrm r}=\bD\cdot\hat\br/\eps_{0}$ the average vanishes because
$\bm{\nabla}\cdot\bD=0$ (Gauss's theorem). Therefore Eq.~\eqref{eq:Fexpand} must start at
$n'=0$, whereas for the radial effective field it is sufficient to start at $n'=1$.

Projection of Eq.~\eqref{eq:Feff} onto the basis of Eq.~\eqref{eq:basis} is the angular inner
product of Eq.~\eqref{eq:inner}: left multiply by $\YY_{mn}^{\dagger}$ and integrate over $4\pi$,
with the expansion of Eq.~\eqref{eq:Fexpand} in the last term,
\begin{equation}
\begin{aligned}
\int_{4\pi}\dd\Omega\;\YY_{mn}^{\dagger}\bF_{\nu}
={}&\int_{4\pi}\dd\Omega\;\YY_{mn}^{\dagger}\sum_{m'n'}\YY_{m'n'}\\
&\times\left[\Jb_{n'}(r)\begin{pmatrix}a_{m'n'}\\ b_{m'n'}\end{pmatrix}
+\int_{0}^{R}\dd r'\;\gb_{n'}(r,r')\,\Phi_{m'n'}(r')\right]\\
&+\int_{4\pi}\dd\Omega\;\YY_{mn}^{\dagger}\Dop\Vn\sum_{m'n'}
\YY_{m'n'}f_{m'n'}(r).
\end{aligned}
\label{eq:projection}
\end{equation}
The sums in the first term on the right start at $n'=1$, because Eqs.~\eqref{eq:expansions} and
\eqref{eq:gmatrix} have no $n=0$ term; the sum in the last term includes $n'=0$, so the radial
monopole is driven only by the compensation term. Using
$\langle\YY_{mn},\YY_{m'n'}\rangle=\delta_{mm'}\delta_{nn'}\bI_{3}$ for $n,n'\ge1$, with the
$n=0$ block one-dimensional, together with the truncation $\bC_{M}$ of Eq.~\eqref{eq:C} to
multipoles of degree $n\le M$, this becomes
\begin{equation}
\sum_{m'n'}\big[\bI_{M}-\bC_{M}(r)\big]_{mn,m'n'}f_{m'n'}(r)
=\Jb_{n}(r)\begin{pmatrix}a_{mn}\\ b_{mn}\end{pmatrix}
+\int_{0}^{R}\dd r'\;\gb_{n}(r,r')\,\Phi_{mn}(r').
\label{eq:projected}
\end{equation}
Here $M$ is the degree at which the material space is truncated: the index pairs of
Eqs.~\eqref{eq:U}, \eqref{eq:C} and \eqref{eq:Fexpand} run over $0\le n\le M$, $|m|\le n$, with
all three columns of Eq.~\eqref{eq:basis} for $n\ge1$ and a one-dimensional $n=0$ block;
$\bI_{M}$ is the identity matrix on that space and $\bC_{M}$ is Eq.~\eqref{eq:C} restricted to it.
The density of Eq.~\eqref{eq:density}, and the rows of Eq.~\eqref{eq:U} entering
Eq.~\eqref{eq:Phif}, are needed for $n\ge1$ only, because the propagation terms of
Eq.~\eqref{eq:Feff} have no $n=0$ component; the radial-scheme supermatrix of
Eq.~\eqref{eq:supermatrix} likewise has no $n=0$ block. This $M$ is distinct from $N_{\max}$,
the maximum degree of the T-matrix expansions (Section~\ref{sec:basis}).
Replacing the
radial integral in Eq.~\eqref{eq:projected} by a quadrature with weights $w_{j}$ at radii
$r_{j}$ ($j=1,\dots,s$, with $s$ the number of shells), and suppressing the multipole indices,
gives
\begin{equation}
\big[\bI_{M}-\bC_{M}(r_{i})\big]f(r_{i})
=\Jb(r_{i})\,\mathbf a
+\sum_{j=1}^{s}w_{j}\,\gb(r_{i},r_{j})\,\Phi(r_{j}),
\label{eq:Cf}
\end{equation}
where $\mathbf a$ collects $(a_{mn},b_{mn})$, while Eq.~\eqref{eq:density} with
$\bp=\Vn\bF_{\nu}$ gives
\begin{equation}
\Phi(r_{i})=\bU(r_{i})\,f(r_{i}).
\label{eq:Phif}
\end{equation}
Define the shell matrix
\begin{equation}
\bX_{M}(r)\equiv \bU(r)\big[\bI_{M}-\bC_{M}(r)\big]^{-1},
\label{eq:X}
\end{equation}
so that $\bX_{M}\big[\bI_{M}-\bC_{M}\big]=\bU$. Multiplying Eq.~\eqref{eq:Cf} on the left by
$\bX_{M}(r_{i})$ gives $\bU(r_{i})f(r_{i})$ on the left, which Eq.~\eqref{eq:Phif} replaces by
$\Phi(r_{i})$:
\begin{equation}
\Phi(r_{i})=\bX_{M}(r_{i})\,\Jb(r_{i})\,\mathbf a
+\sum_{j=1}^{s}w_{j}\,\bX_{M}(r_{i})\,\gb(r_{i},r_{j})\,\Phi(r_{j}).
\label{eq:discrete}
\end{equation}
Equation~\eqref{eq:discrete} is Eq.~(54) of Ref.~\cite{bi2013} with $\bU\to \bX_{M}$. The replacement is
exact after truncation on a shell over which the permittivity is constant on the sphere.

To verify this, let
$P_{M}$ be the orthogonal projection, with respect to Eq.~\eqref{eq:inner}, onto the multipoles of
degree $n\le M$. For a vector field
$\boldsymbol{\psi}=\sum_{m'n'}\YY_{m'n'}\psi_{m'n'}$ in the truncated space, the projection is the
identity,
\begin{equation}
P_{M}\boldsymbol{\psi}=\sum_{n=1}^{M}\sum_{m=-n}^{n}\YY_{mn}\,\langle\YY_{mn},\boldsymbol{\psi}\rangle
+\YY_{00}\,\langle\YY_{00},\boldsymbol{\psi}\rangle=\boldsymbol{\psi}.
\label{eq:PM}
\end{equation}
On a fixed
shell, $\Vn(r,\Omega)$ and $\Dop(\Omega)\Vn(r,\Omega)$ act on the angular variable by pointwise
multiplication, so projecting the product gives
\begin{equation}
\begin{aligned}
P_{M}\bA P_{M}\boldsymbol{\psi}
&=\sum_{mn}\YY_{mn}\,\big\langle\YY_{mn},\bA\boldsymbol{\psi}\big\rangle\\
&=\sum_{mn,m'n'}\YY_{mn}
\left(\int_{4\pi}\dd\Omega\;\YY_{mn}^{\dagger}\bA\YY_{m'n'}\right)\psi_{m'n'}
\end{aligned}
\label{eq:compression}
\end{equation}
for any $3\times3$ tensor field $\bA(\Omega)$; no approximation is involved. The sums run
over the index pairs of Eq.~\eqref{eq:PM}, with $\YY_{00}$ the single $n=0$ function. Comparing
Eq.~\eqref{eq:compression} with Eqs.~\eqref{eq:U} and~\eqref{eq:C}, first with
$\bA=\Vn$ and then with $\bA=\Dop\Vn$, identifies
\begin{equation}
\bU=k^{2}r^{2}P_{M}\Vn P_{M},\qquad
\bC_{M}=P_{M}\Dop\Vn P_{M},\qquad
P_{M}\big(\bI-\Dop\Vn\big)P_{M}=\bI_{M}-\bC_{M},
\label{eq:UCcomp}
\end{equation}
where the last equality uses $P_{M}^{2}=P_{M}$ and $P_{M}\bI P_{M}=P_{M}=\bI_{M}$.
Equation~\eqref{eq:X} is therefore the solution operator of the truncated equation.

Every basis function of
Eq.~\eqref{eq:expansions} lies at each point either along $\hat{\br}$---the third column of
$\YY_{mn}$---or perpendicular to it, and $\Vr$ multiplies the former by $\chi/\mt^{2}$ and the
latter by $\chi$. Hence, on a uniform shell, where $\chi$ and $\mt$ are constant,
$\Vr$ commutes with $P_{M}$: $P_{M}\Vr=\Vr P_{M}=P_{M}\Vr P_{M}$. With
$\Vn=\Vr(\bI-\Dop\Vn)$ from Eq.~\eqref{eq:identity},
\begin{equation}
k^{2}r^{2}P_{M}\Vn P_{M}=k^{2}r^{2}P_{M}\Vr(\bI-\Dop\Vn)P_{M}
=k^{2}r^{2}\Vr\,P_{M}\big(\bI-\Dop\Vn\big)P_{M},
\label{eq:invariance}
\end{equation}
Substituting Eq.~\eqref{eq:invariance} into Eq.~\eqref{eq:X} and using
$P_{M}(\bI-\Dop\Vn)P_{M}=\bI_{M}-\bC_{M}$ of Eq.~\eqref{eq:UCcomp} gives
\begin{equation}
\bX_{M}=k^{2}r^{2}P_{M}\Vn P_{M}\big[\bI_{M}-\bC_{M}\big]^{-1}
=k^{2}r^{2}\Vr P_{M}=k^{2}r^{2}P_{M}\Vr P_{M}.
\label{eq:exact}
\end{equation}
On a uniform shell $\bX_{M}$ is independent of $\bnu$ altogether, and its dependence on $M$ is only that
of the projected tensor $k^{2}r^{2}P_{M}\Vr P_{M}$: enlarge the basis and $\bX_{M}$ acquires the new entries that $k^{2}r^{2}P_{M}\Vr P_{M}$
acquires, nothing else. Equation~\eqref{eq:exact} is the discrete counterpart of
Eq.~\eqref{eq:identity} on a uniform shell, and it is the precise sense in which the reformulation
reproduces the radial recursion there.

However, Eq.~\eqref{eq:exact} is not the projection of Eq.~\eqref{eq:identity}.
Sandwiching Eq.~\eqref{eq:identity} between $P_{M}$ gives
$P_{M}\Vn(\bI-\Dop\Vn)^{-1}P_{M}=P_{M}\Vr P_{M}$. Because projection and inversion do not
commute,
\begin{equation}
\begin{aligned}
\bX_{M}&=k^{2}r^{2}P_{M}\Vn P_{M}\big[\bI_{M}-\bC_{M}\big]^{-1}
=k^{2}r^{2}P_{M}\Vn P_{M}\big[P_{M}(\bI-\Dop\Vn)P_{M}\big]^{-1}\\
&\neq k^{2}r^{2}P_{M}\Vn(\bI-\Dop\Vn)^{-1}P_{M}
=k^{2}r^{2}P_{M}\Vr P_{M}.
\end{aligned}
\label{eq:noncommute}
\end{equation}
Equality in Eq.~\eqref{eq:noncommute} holds on a uniform shell, where it reduces to
Eq.~\eqref{eq:exact}; on a shell that is not uniform, such as an incomplete sphere, the two sides
differ.

The difference can be written in closed form. With
$\Vn=\Vr(\bI-\Dop\Vn)$ from Eq.~\eqref{eq:identity} and
$P_{M}(\bI-\Dop\Vn)P_{M}=\bI_{M}-\bC_{M}$ of Eq.~\eqref{eq:UCcomp}, Eq.~\eqref{eq:X} reads
\begin{equation}
\bX_{M}=k^{2}r^{2}P_{M}\Vr\big(\bI-\Dop\Vn\big)P_{M}\big[\bI_{M}-\bC_{M}\big]^{-1},
\label{eq:Xsplit}
\end{equation}
With $Q_{M}=\bI-P_{M}$, split
$(\bI-\Dop\Vn)P_{M}=P_{M}(\bI-\Dop\Vn)P_{M}+Q_{M}(\bI-\Dop\Vn)P_{M}
=(\bI_{M}-\bC_{M})+Q_{M}(\bI-\Dop\Vn)P_{M}$. Substituting this into
Eq.~\eqref{eq:Xsplit}, the first term is $k^{2}r^{2}P_{M}\Vr P_{M}$ and the second is
\begin{equation}
\bX_{M}-k^{2}r^{2}P_{M}\Vr P_{M}
=k^{2}r^{2}P_{M}\Vr Q_{M}\big(\bI-\Dop\Vn\big)P_{M}\big[\bI_{M}-\bC_{M}\big]^{-1},
\label{eq:deficit}
\end{equation}
which vanishes whenever $P_{M}\Vr=\Vr P_{M}$, as on a uniform shell, since then
$P_{M}\Vr Q_{M}=\Vr P_{M}(\bI-P_{M})=\Vr\big(P_{M}-P_{M}^{2}\big)=0$.

The algebra of this section is checked by direct evaluation on the
shell matrix $\bX_{M}=\bU(\bI_{M}-\bC_{M})^{-1}$ of Eq.~\eqref{eq:X}, before the reciprocity
projection of Eq.~\eqref{eq:recip}. On a uniform shell ($\mt=1.5$ everywhere) the pointwise composite $\Vn(\bI-\Dop\Vn)^{-1}$ reproduces $\Vr$ to
$1.5\times10^{-14}$ at arbitrary facet orientations, and $\bX_{M}$ reproduces
$k^{2}r^{2}P_{M}\Vr P_{M}$ to $7.1\times10^{-16}$ for $M=1$ to $8$ and for every subset of the
multipole columns. On a shell that
crosses an interface (the same $\mt=1.5$ inside a triaxial ellipsoid of semiaxes $1.25,0.95,0.70$,
$1$ outside), the equality in Eq.~\eqref{eq:exact} fails: $\bX_{M}$ departs from
$k^{2}r^{2}P_{M}\Vr P_{M}$ by $7.1\%$ at $M=2$ and $5.1\%$ at $M=8$, decreasing
slowly, and is no longer reciprocal; for the real permittivity used here the reciprocity defect,
$4.5$--$5.9\%$, coincides with the departure from Hermiticity. The departure is insensitive to the number of polar
nodes ($0.0691$ to $0.0694$ between $n_{\theta}=40$ and $320$ at $M=3$), so it is a truncation
effect and not a quadrature artifact.

One qualification concerns the shell matrix on a shell that crosses an interface. A shell
matrix is reciprocal when $S\bX_{M}^{\mathsf T}S=\bX_{M}$, where $S=\operatorname{diag}(s_{j})$ with
$s_{j}=-1$ on the first component of each $(m,n)$ triplet and $s_{j}=+1$ on the remaining two,
and where the transpose, not the adjoint, is taken. Since $\Vr$ is diagonal in the spherical
frame with entries $\chi,\chi,\chi/\mt^{2}$, it is symmetric under transpose for complex $\eps$
as well, and the projected tensor $P_{M}\Vr P_{M}$ is reciprocal at every order. The matrix
$\bX_{M}=\bU(\bI_{M}-\bC_{M})^{-1}$ of Eq.~\eqref{eq:X} is not: on a shell that crosses an
interface, it departs from $k^{2}r^{2}P_{M}\Vr P_{M}$ as noted above, and the departure carries a
non-reciprocal part whose relative residual is $3.6\%$ at $M=17$.
In the calculations reported below, $\bX_{M}$ is therefore replaced by its orthogonal projection onto the
reciprocal subspace,
\begin{equation}
\mathcal{R}(\bX_{M})=\tfrac12\big(\bX_{M}+S\bX_{M}^{\mathsf T}S\big),
\label{eq:recip}
\end{equation}
which is idempotent and restores $S\mathcal{R}(\bX_{M})^{\mathsf T}S=\mathcal{R}(\bX_{M})$ at every finite order. Because the exact
solution is itself reciprocal, the projection removes only the part of the truncation error that
the solution cannot contain. For a reciprocal medium, that is, for a scalar complex $\eps$
including absorbing media, it changes $Q_{\mathrm{ext}}$ by $4\times10^{-6}$ at $N_{\max}=18$
with $120$ shells and $128$ polar nodes, and it removes the negative absorption returned by the
unmodified matrix for lossless scatterers. All
normal-vector results reported in Section~\ref{sec:results} use the projected matrix of
Eq.~\eqref{eq:recip}.

Separating the self-term in Eq.~\eqref{eq:discrete},
\begin{equation}
\Big[\bI-w_{s}\bX_{M}(r_{s})\,\gb(r_{s},r_{s})\Big]\Phi(r_{s})
=\bX_{M}(r_{s})\left[\Jb(r_{s})\mathbf a
+\sum_{j=1}^{s-1}w_{j}\,\gb(r_{s},r_{j})\,\Phi(r_{j})\right],
\label{eq:self}
\end{equation}
which replaces Eq.~(56) of Ref.~\cite{bi2013}. Inverting,
\begin{equation}
\Phi(r_{s})=w_{s}^{-1}\bQ\left[\Jb(r_{s})\mathbf a
+\Hb(r_{s})\,\ii k\sum_{j=1}^{s-1}w_{j}\,\Jb^{\mathsf T}(r_{j})\,\Phi(r_{j})\right],
\label{eq:Phi}
\end{equation}
with the single shell matrix
\begin{equation}
\boxed{\;\bQ=w_{s}
\Big[\bI-w_{s}\bX_{M}(r_{s})\,\gb(r_{s},r_{s})\Big]^{-1}\bX_{M}(r_{s})\;}
\label{eq:Q}
\end{equation}
in place of Eq.~(58) of Ref.~\cite{bi2013}. Equation~\eqref{eq:Phi} reproduces Eq.~(59) of
Ref.~\cite{bi2013} with $\bQ$ of Eq.~\eqref{eq:Q}. The step from Eq.~\eqref{eq:self} to Eq.~\eqref{eq:Phi} uses
$\gb_{n}(r,r')=\ii k\Hb_{n}(r)\Jb_{n}^{\mathsf T}(r')$ for $r>r'$, exactly as in the
radial case, because the kernel is unchanged. Table~\ref{tab:sizes} summarizes the sizes of the
objects appearing in this section.

\begin{table}[H]
\centering
\small
\caption{\textbf{Sizes of the matrices used in the discretization.} The material space has
dimension $d_{M}=3M(M+2)+1$: three columns of Eq.~\eqref{eq:basis} for each $(m,n)$ with
$1\le n\le M$, $|m|\le n$, plus the radial monopole at $n=0$. The mode space of the T-matrix
has dimension $N_{T}=2N_{\max}(N_{\max}+2)$; vectors and densities are shown with one column
per incident mode, so a single incident field gives a single column. The $n=0$ block is
one-dimensional and the propagation terms have no $n=0$ component, so their $n=0$ row or
column vanishes.}
\label{tab:sizes}
\begin{tabular}{lll}
\hline\hline
Object & Size & Introduced in \\
\hline
$\YY_{mn}$ ($n\ge1$) & $3\times3$ & Eq.~\eqref{eq:basis} \\
$\YY_{00}$ & $3\times1$ & Eq.~\eqref{eq:Y00} \\
$f_{m'n'}$ ($n'\ge1$), $\Phi_{mn}$ ($n\ge1$) & $3\times1$ & Eqs.~\eqref{eq:Fexpand}, \eqref{eq:density} \\
$f_{00}$ & $1\times1$ (scalar) & Eq.~\eqref{eq:f00} \\
$\binom{a_{mn}}{b_{mn}}$ & $2\times1$ & Eq.~\eqref{eq:expansions} \\
$\Jb_{n}$, $\Hb_{n}$ ($n\ge1$) & $3\times2$ & Eq.~\eqref{eq:JnHn} \\
$\gb_{n}$ ($n\ge1$) & $3\times3$ & Eq.~\eqref{eq:gmatrix} \\
\hline
$f(r_{i})$ & $d_{M}\times N_{T}$ & Eq.~\eqref{eq:Cf} \\
$\Phi(r_{i})$ & $d_{M}\times N_{T}$, $n=0$ row unused & Eq.~\eqref{eq:Phif} \\
$\mathbf a$ & $N_{T}\times1$, or $N_{T}\times N_{T}$ & Eq.~\eqref{eq:Cf} \\
$\Jb(r_{i})$, $\Hb(r_{i})$ & $d_{M}\times N_{T}$, $n=0$ row zero & Eqs.~\eqref{eq:Cf}, \eqref{eq:Phi} \\
$\gb(r_{i},r_{j})$ & $d_{M}\times d_{M}$, $n=0$ row and column zero & Eq.~\eqref{eq:Cf} \\
$\bI_{M}$, $\bC_{M}$, $\bU(r_{i})$, $\bX_{M}(r_{i})$, $\bQ$ & $d_{M}\times d_{M}$ &
Eqs.~\eqref{eq:C}, \eqref{eq:U}, \eqref{eq:X}, \eqref{eq:Q} \\
\hline\hline
\end{tabular}
\end{table}

\subsection{The T-matrix and its iterative formula}
\label{sec:tmatrix}

The T-matrix follows from Eq.~\eqref{eq:Feff} in the far zone, as in Eq.~(52) of
Ref.~\cite{bi2013},
\begin{equation}
\bT_{mn,m'n'}(r_{s})=\ii k\int_{0}^{r_{s}}\dd r'\;\Jb_{n}^{\mathsf T}(r')\,
\Phi_{mn,m'n'}(r'),
\label{eq:T}
\end{equation}
and its quadrature is
\begin{equation}
\bT(r_{s})=\ii k\sum_{j=1}^{s}w_{j}\,\Jb^{\mathsf T}(r_{j})\,\Phi(r_{j}).
\label{eq:Tsum}
\end{equation}
Splitting off the last term and using Eq.~\eqref{eq:Phi},
\begin{equation}
\bT(r_{s})=\underbrace{\ii k\sum_{j=1}^{s-1}w_{j}\Jb^{\mathsf T}(r_{j})\Phi(r_{j})}_{\displaystyle \bq}
+\ii k\,\Jb^{\mathsf T}(r_{s})\,\bQ\Big[\Jb(r_{s})\mathbf a+\Hb(r_{s})\bq\Big],
\label{eq:Tq}
\end{equation}
so that, with the four shell matrices
\begin{equation}
\bQ_{11}=\ii k\,\Jb^{\mathsf T}\bQ\,\Jb,\qquad
\bQ_{12}=\ii k\,\Jb^{\mathsf T}\bQ\,\Hb,\qquad
\bQ_{21}=\ii k\,\Hb^{\mathsf T}\bQ\,\Jb,\qquad
\bQ_{22}=\ii k\,\Hb^{\mathsf T}\bQ\,\Hb,
\label{eq:Qij}
\end{equation}
all evaluated at $r_{s}$, Eq.~\eqref{eq:Tq} is
\begin{equation}
\bT(r_{s})=\bQ_{11}+\big(\bI+\bQ_{12}\big)\bq .
\label{eq:Tq2}
\end{equation}
This is Eq.~(60) of Ref.~\cite{bi2013}, with $\bQ$ of Eq.~\eqref{eq:Q}.

Only these four blocks enter the recursion: since neither $\Jb$ nor $\Hb$ has an
$n=0$ row, the $n=0$ row and column of $\bQ$ are never sampled.

It remains to express $\bq$ through the T-matrix of the inner sphere. The field at
$r_{j}<r_{s}$ computed with the first $s-1$ shells is related to the field computed with
$s$ shells by
\begin{equation}
\Phi^{(s)}(r_{j})=\Phi^{(s-1)}(r_{j})\big(\bI+\bpm\big),
\label{eq:pdef}
\end{equation}
which is Eq.~(62) of Ref.~\cite{bi2013}; the matrix $\bpm$ accounts for the field that the
$s$-th shell scatters back into the inner region. Substituting Eq.~\eqref{eq:pdef} into
Eq.~\eqref{eq:discrete} at $r_{i}<r_{s}$ and subtracting the equation satisfied by
$\Phi^{(s-1)}$ leaves
\begin{equation}
\bX_{M}(r_{i})\,\Jb(r_{i})\,\mathbf a\,\bpm
=\bX_{M}(r_{i})\,\gb(r_{i},r_{s})\,\bQ
\Big[\Jb(r_{s})\mathbf a+\Hb(r_{s})\bq\Big],
\label{eq:peq2}
\end{equation}
and comparison with Eq.~\eqref{eq:gn} for $r_{i}<r_{s}$ gives, with $\mathbf a$ read as the unit
matrix of the mode space,
\begin{equation}
\bpm=\bQ_{21}+\bQ_{22}\bq .
\label{eq:p}
\end{equation}
Combining Eqs.~\eqref{eq:pdef}, \eqref{eq:p} and the definition of $\bq$ in
Eq.~\eqref{eq:Tq}, which is $\bT(r_{s-1})(\bI+\bpm)=\bq$, yields
\begin{equation}
\Big[\bI-\bT(r_{s-1})\,\bQ_{22}\Big]\bq=\bT(r_{s-1})\big(\bI+\bQ_{21}\big),
\label{eq:qsolve}
\end{equation}
and hence
\begin{equation}
\bq=\Big[\bI-\bT(r_{s-1})\,\bQ_{22}\Big]^{-1}\bT(r_{s-1})\big(\bI+\bQ_{21}\big).
\label{eq:qfinal}
\end{equation}
Substituting Eq.~\eqref{eq:qfinal} into Eq.~\eqref{eq:Tq2} gives the iterative formula
\begin{equation}
\boxed{\;
\bT(r_{s})=\bQ_{11}
+\big(\bI+\bQ_{12}\big)
\Big[\bI-\bT(r_{s-1})\,\bQ_{22}\Big]^{-1}
\bT(r_{s-1})
\big(\bI+\bQ_{21}\big)\;}
\label{eq:final}
\end{equation}
with $\bQ$ given by Eq.~\eqref{eq:Q} and the four blocks by Eq.~\eqref{eq:Qij}. For
$\bnu=\hat{\br}$, Eq.~\eqref{eq:C} gives $\bC=0$, Eq.~\eqref{eq:discrete} gives $\bX_{M}=\bU$,
Eq.~\eqref{eq:Q} reduces to Eq.~(58) of Ref.~\cite{bi2013} with the supermatrix of its Eq.~(23), and
Eqs.~\eqref{eq:Qij}--\eqref{eq:final} reproduce Eqs.~(60)--(68) of that appendix and
Eq.~(17) of the paper term by term.

\subsection{The radial direction in the material space}
\label{sec:radial}

The radial scheme rests on a property of the material tensor that is explicit when it acts on
the radial unit vector,
\begin{equation}
\Vn\,\hat{\br}=\chi\hat{\br}-\frac{\chi^{2}}{\mt^{2}}\,(\bnu\cdot\hat{\br})\,\bnu,
\label{eq:Vrhat}
\end{equation}
and $\Vn\hat{\br}$ is parallel to $\hat{\br}$ only when $\bnu\cdot\hat{\br}\in\{0,\pm1\}$, that is, on
facets parallel or perpendicular to $\hat{\br}$. In the radial case $\bnu=\hat{\br}$ this reduces
to $\Vn\hat{\br}=(\chi/\mt^{2})\hat{\br}$: the radial direction decouples from the two transverse
ones, matching the $\hat{\br}\hat{\br}^{\mathsf T}\delta$ term of the shell operator in
Eq.~\eqref{eq:Gr}, and the radial scheme eliminates it. For an inclined facet,
$0<|\bnu\cdot\hat{\br}|<1$, the second term of Eq.~\eqref{eq:Vrhat} is transverse to $\hat{\br}$,
so that elimination is unavailable; instead the mixing is removed by the compensation matrix
$\bC_{M}$ of Eq.~\eqref{eq:C}, which on a uniform shell gives $\bX_{M}=k^{2}r^{2}P_{M}\Vr P_{M}$ of
Eq.~\eqref{eq:exact} for any $\bnu$.

\subsection{Observables}
\label{sec:numerics_impl}

For a particle in a fixed orientation illuminated along $\hat{\mathbf z}$, the far-zone field in
the forward-scattering alignment (FSA) convention is
\begin{equation}
\begin{pmatrix}E^{\mathrm{sca}}_{h}(r\hat{\mathbf n})\\ E^{\mathrm{sca}}_{v}(r\hat{\mathbf n})\end{pmatrix}
=\frac{\ee^{\ii kr}}{r}
\begin{pmatrix}S_{hh}(\hat{\mathbf n}) & S_{hv}(\hat{\mathbf n})\\ S_{vh}(\hat{\mathbf n}) & S_{vv}(\hat{\mathbf n})\end{pmatrix}
\begin{pmatrix}E_{h}\\ E_{v}\end{pmatrix},
\label{eq:farfield}
\end{equation}
where $\hat{\mathbf h}$ and $\hat{\mathbf v}$ are the horizontal and vertical polarization unit
vectors transverse to $\hat{\mathbf n}$, $E_{h,v}$ are the incident components, and $S$ is the
amplitude-scattering matrix, with the dimension of length. With $S^{b}_{pp}=S_{pp}(-\hat{\mathbf z})$
and $S^{f}_{pp}=S_{pp}(\hat{\mathbf z})$ the back- and forward-scattering amplitudes ($p=h,v$),
the backscattering cross sections, the single-particle differential reflectivity and the
single-particle contribution to the specific differential phase are
\begin{equation}
\sigma_{\mathrm{bsca},h}=4\pi|S^{b}_{hh}|^{2},\qquad
\sigma_{\mathrm{bsca},v}=4\pi|S^{b}_{vv}|^{2},\qquad
\sigma_{\mathrm{bsca},p}=4\pi\big\langle|S^{b}_{pp}|^{2}\big\rangle
\quad\text{(orientation average)},
\label{eq:sigma}
\end{equation}
\begin{equation}
z_{dr}=10\log_{10}\frac{\sigma_{\mathrm{bsca},h}}{\sigma_{\mathrm{bsca},v}},\qquad
K_{dp}=\frac{2\pi}{k}\operatorname{Re}\big(S^{f}_{hh}-S^{f}_{vv}\big)
=\lambda\operatorname{Re}\big(S^{f}_{hh}-S^{f}_{vv}\big),
\label{eq:zdr}
\end{equation}
in decibels and area, respectively. These are the single-scattering inputs of polarimetric radar
forward operators such as ZJU-AERO \cite{xie2024}. For random orientation, the phase matrix is
\begin{equation}
P_{ij}(\theta)=\frac{4\pi F_{ij}(\theta)}{k^{2}C_{\mathrm{sca}}},\qquad
i,j\in\{1,2,3,4\},\qquad
\frac{1}{2}\int_{-1}^{1}P_{11}(\mu)\,\dd\mu=1,
\label{eq:phasedef}
\end{equation}
where $F_{ij}$ is the scattering matrix in the $(I,Q,U,V)$ Stokes basis, with scattered Stokes
vector $(k^{2}r^{2})^{-1}F$ times the incident one, and $C_{\mathrm{sca}}$ is the scattering cross
section.

\section{Results}
\label{sec:results}

\begin{figure}[!t]
\centering
\includegraphics[width=0.70\textwidth]{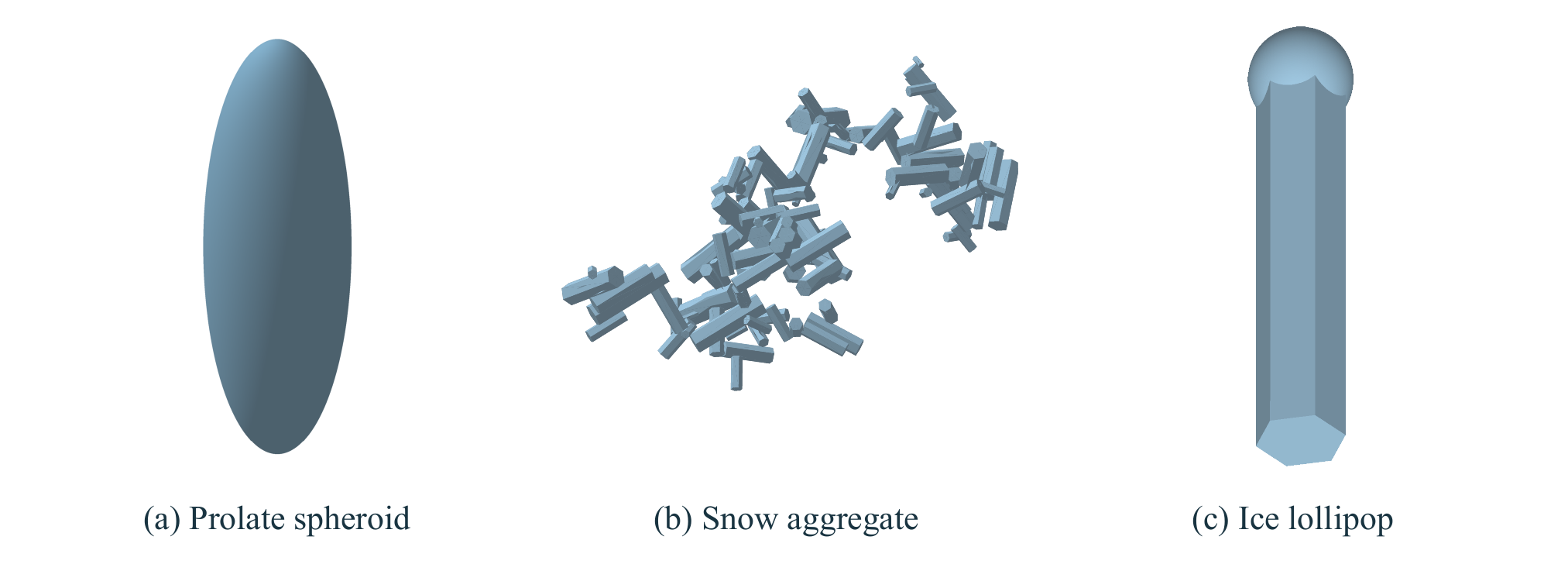}
\caption{\textbf{Particle models used in this section.} (a) Prolate spheroid; (b) snow
aggregate SN106, composed of 106 hexagonal columns; (c) ice lollipop, a sphere joined to a
hexagonal prism.}
\label{fig:shapes}
\end{figure}

\noindent We compare complete T-matrix calculations with reference solutions and resolve the
approach to the reference as the truncation order is raised. The calculations below use three particle
models, shown in Figure~\ref{fig:shapes}: a prolate spheroid
(Figures~\ref{fig:spheroid_a} and~\ref{fig:spheroid_b}), the snow aggregate SN106, composed of
106 hexagonal columns (Figure~\ref{fig:sn106}), and an ice lollipop (Figure~\ref{fig:ice}). The numerical parameters of
these calculations are collected in Table~\ref{tab:params}. In all of them, the two truncations of
Section~\ref{sec:disc} are set equal, $M=N_{\max}$, and are raised together.

\begin{table}[!t]
\centering
\small
\setlength{\tabcolsep}{4pt}
\caption{\textbf{Numerical parameters of the calculations in
Table~\ref{tab:eff} and Figures~\ref{fig:spheroid_a}--\ref{fig:conv}.} Each entry is
$N_{\max}/R/Q_{\theta}$: $N_{\max}$ is the maximum degree of the T-matrix expansion, equal to
the material-space truncation $M$; $R$ is the number of radial shells (radial quadrature points)
and $Q_{\theta}$ the number of polar quadrature nodes. The normal-vector entries use the
reciprocity-projected matrix of Eq.~\eqref{eq:recip}. $R$ and $Q_{\theta}$ are not always the same
for the two formulations.}
\label{tab:params}
\begin{tabular}{llcc}
\hline\hline
Figure/Table & Case & Radial IITM & Normal-vector IITM \\
 & & $N_{\max}/R/Q_{\theta}$ & $N_{\max}/R/Q_{\theta}$ \\
\hline
Table~\ref{tab:eff} & 2:1 spheroid, $kc=5.5$ & $56/240/128$ & $64/240/128$ \\
\ref{fig:spheroid_a}(a--f) & 3:1 spheroid, $kc=30$ & $298/8641/600$ & $186/4321/600$ \\
\ref{fig:spheroid_a}(g--l) & 10:1 spheroid, $kc=100$ & $274/7201/640$ & $266/7201/640$ \\
\ref{fig:spheroid_b}(a--f) & 3:1 spheroid, $kc=200$ & $323/10669/960$ & $323/10669/960$ \\
\ref{fig:spheroid_b}(g--l) & 3:1 spheroid, $kc=400$ & $587/21337/2160$ & $571/21337/1440$ \\
\ref{fig:sn106} & SN106, 35.5\,GHz & $81/80/200$ & $45/160/512$; $61/160/512$ \\
\ref{fig:ice}(a--c) & Ice lollipop, 2.7\,GHz & $8$--$36\,/\,120\,/\,1600$ & $8$--$36\,/\,120\,/\,1600$ \\
\ref{fig:conv}(a) & 10:1 spheroid, $kc=100$ & $162$--$274\,/\,3601\,/\,640$ & $162$--$258\,/\,3601\,/\,640$ \\
\ref{fig:conv}(b,c) & Ice lollipop, 2.7\,GHz & $8$--$36\,/\,120\,/\,1600$ & $8$--$36\,/\,120\,/\,1600$ \\
\hline\hline
\end{tabular}
\end{table}

\subsection{Spheroids}
\label{sec:res_spheroid}

\begin{table}[!t]
\centering
\small
\caption{\textbf{Efficiencies of a randomly oriented 2:1 prolate spheroid} ($kc=5.5$, $\mt=1.5+0.1\ii$), with
$Q=C/(\pi a_{\mathrm{eff}}^{2})$ for the radius $a_{\mathrm{eff}}$ of the volume-equivalent
sphere. The EBCM and SVM rows agree to all five quoted
decimals. The last two rows give
$10^{5}\Delta$ with $\Delta=Q-Q_{\mathrm{EBCM}}$.}
\label{tab:eff}
\begin{tabular}{lccc}
\hline\hline
Method & $Q_{\mathrm{ext}}$ & $Q_{\mathrm{sca}}$ & $Q_{\mathrm{abs}}$ \\
\hline
EBCM & 3.28535 & 2.29028 & 0.99507 \\
SVM & 3.28535 & 2.29028 & 0.99507 \\
Radial IITM & 3.28513 & 2.29015 & 0.99498 \\
Normal-vector IITM & 3.28535 & 2.29030 & 0.99506 \\
\hline
$10^{5}\Delta$, radial & $-22$ & $-13$ & $-9$ \\
$10^{5}\Delta$, normal-vector & $0$ & $+2$ & $-1$ \\
\hline\hline
\end{tabular}
\end{table}

\noindent Table~\ref{tab:eff} compares the efficiencies of a randomly oriented 2:1 prolate spheroid at $kc=5.5$
with the EBCM \cite{waterman1965,waterman1971,mishchenko1998} and the exact
SVM \cite{ding2023,ding2025}.
The two agree to the five quoted decimals. The normal-vector values agree with them to four
decimals (five for $Q_{\mathrm{ext}}$), the radial values to three: the relative deviations are at
most $0.001\%$ for the normal-vector calculation and $0.006$--$0.009\%$ for the radial one. The
two IITM rows use direct Gauss quadrature in $r$ with 240 layers and 128 polar nodes per cap,
at $N_{\max}=56$ (radial) and $N_{\max}=64$ (normal-vector); these parameters are included in
Table~\ref{tab:params}.

\begin{figure}[!tb]
\centering
\includegraphics[width=\textwidth]{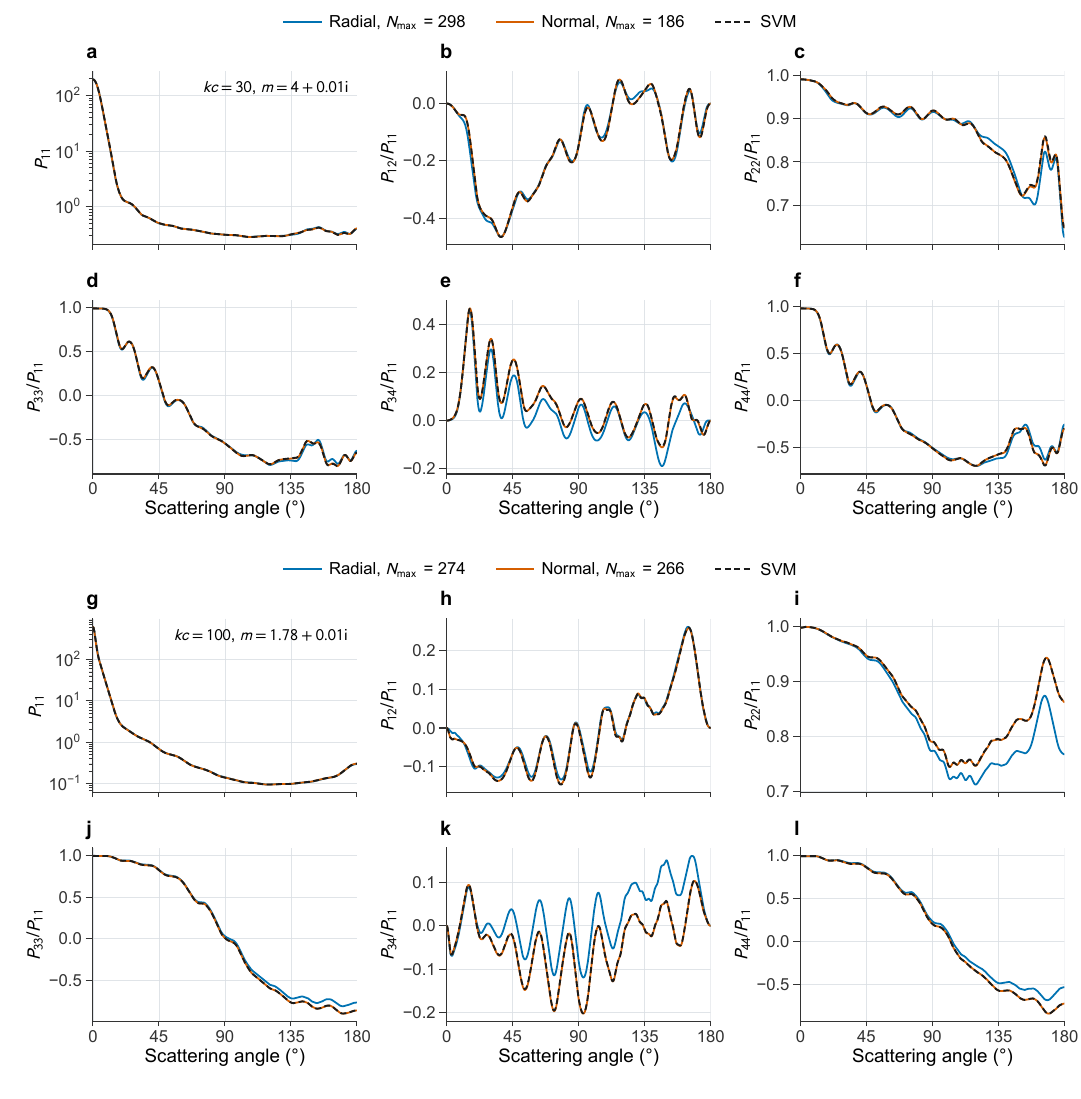}
\caption{\textbf{Random-orientation phase matrix $P$ of prolate spheroids.} (a)--(f) Aspect ratio 3:1, $kc=30$, $\mt=4+0.01\ii$: radial at $N_{\max}=298$, normal-vector at $N_{\max}=186$. (g)--(l) Aspect ratio 10:1, $kc=100$, $\mt=1.78+0.01\ii$: radial at $N_{\max}=274$, normal-vector at $N_{\max}=266$. In each block, (a),(g) show $P_{11}$ and the remaining panels the normalized elements $P_{12}/P_{11}$, $P_{22}/P_{11}$, $P_{33}/P_{11}$, $P_{34}/P_{11}$ and $P_{44}/P_{11}$, against the SVM reference (dashed). Blue: radial formulation; red: normal-vector formulation. The normal-vector curves lie on the reference in every panel; the radial curves depart from it in the normalized elements.}
\label{fig:spheroid_a}
\end{figure}

\begin{figure}[!tb]
\centering
\includegraphics[width=\textwidth]{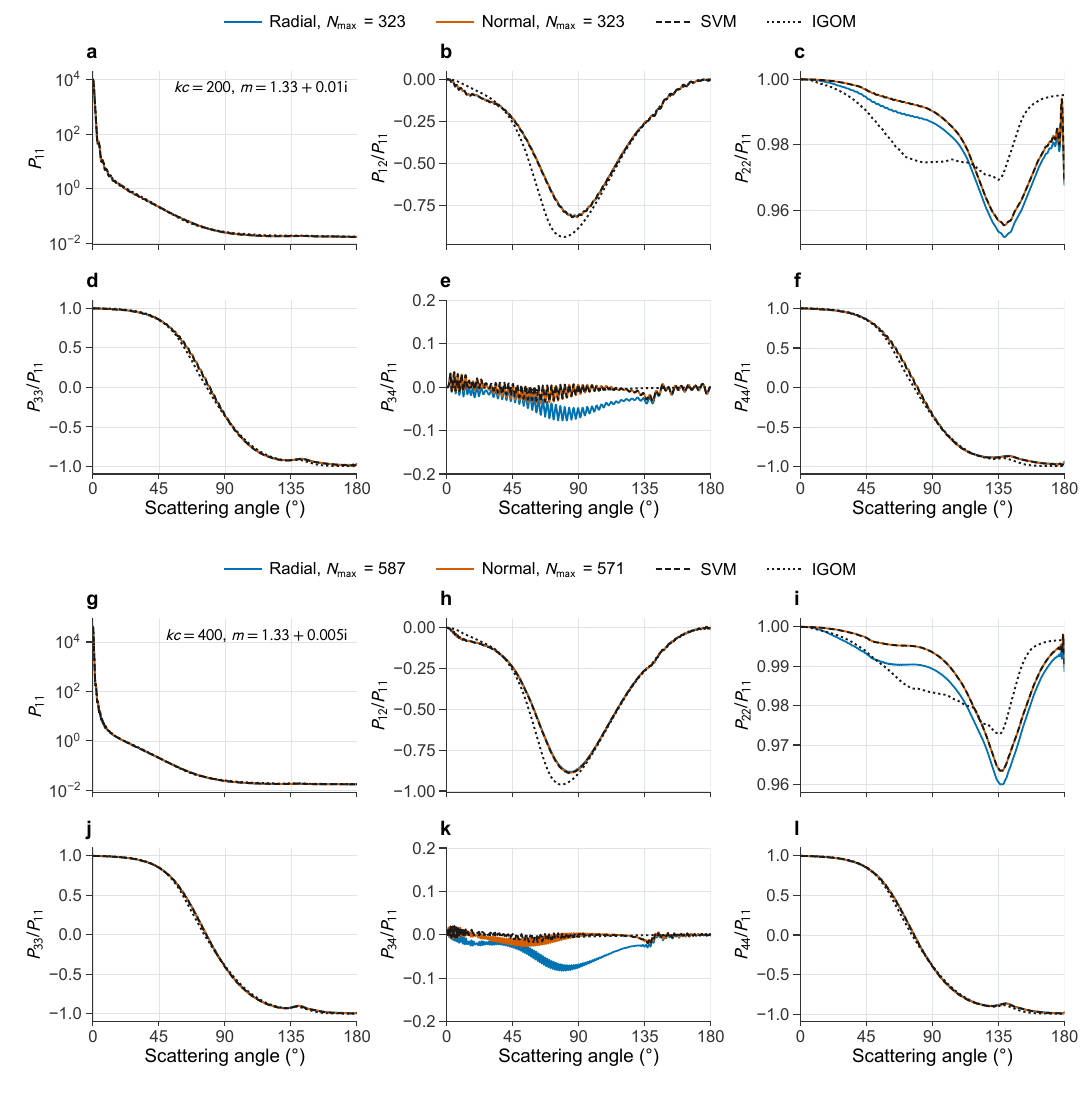}
\caption{\textbf{Random-orientation phase matrix $P$ of prolate spheroids.} (a)--(f) Aspect ratio 3:1, $kc=200$, $\mt=1.33+0.01\ii$: radial and normal-vector at $N_{\max}=323$, against SVM (dashed) and IGOM (dotted). (g)--(l) Aspect ratio 3:1, $kc=400$, $\mt=1.33+0.005\ii$: radial at $N_{\max}=587$, normal-vector at $N_{\max}=571$, against SVM (dashed) and IGOM (dotted). In each block, (a),(g) show $P_{11}$ and the remaining panels the normalized elements. In (a)--(f) the normal-vector curves lie on the SVM reference, the radial curves depart in $P_{34}/P_{11}$ ((e)) and, slightly, in $P_{22}/P_{11}$ ((c)), and IGOM departs from SVM in $P_{12}/P_{11}$ ((b)), $P_{22}/P_{11}$ ((c)), $P_{33}/P_{11}$ ((d)) and $P_{44}/P_{11}$ ((f)). In (g)--(l) the normal-vector curves reproduce the SVM reference in all six panels: to within $0.003$ in the four normalized elements other than $P_{34}/P_{11}$, and in $P_{34}/P_{11}$ to within $0.012$, the difference being a smooth offset between $20^{\circ}$ and $70^{\circ}$; in $P_{34}/P_{11}$ ((k)) the radial curve drops to $-0.08$ while the normal-vector curve stays within $\pm0.026$, and IGOM stays within $0.006$ of zero; IGOM also departs from SVM in $P_{12}/P_{11}$ ((h)), $P_{33}/P_{11}$ ((j)) and $P_{44}/P_{11}$ ((l)) near $70^{\circ}$, as in (b), (d) and (f).}
\label{fig:spheroid_b}
\end{figure}

\noindent Figures~\ref{fig:spheroid_a} and~\ref{fig:spheroid_b} compare the random-orientation phase matrix $P$
computed with the radial material matrix $k^{2}r^{2}P_{M}\Vr P_{M}$ (``Radial'') and with the normal-vector
matrix $\bX_{M}=\bU(\bI_{M}-\bC_{M})^{-1}$ (``Normal''), each at the order in the legend; the phase matrix and the polarimetric variables are defined in Section~\ref{sec:derivation}. In each block the first panel is
$P_{11}$ and the remaining five are the ratios $P_{ij}/P_{11}$. The spheroids are randomly oriented, against the
SVM values of Ding and Yang at $kc=30$, $100$, $200$ and $400$ and against the asymptotic improved
geometric optics method (IGOM) \cite{yang1996,bi2009} at $kc=200$ and $400$.

Figure~\ref{fig:spheroid_a}(a)--(f) shows a 3:1 spheroid with $\mt=4+0.01\ii$ at $kc=30$, the highest-contrast case.
The normal-vector calculation at $N_{\max}=186$ reproduces the SVM reference in every panel, to within
$0.01$ in the normalized elements. The radial calculation at the higher order $N_{\max}=298$ reproduces
$P_{11}$ to within $5\%$ but departs in all five normalized elements: in $P_{12}/P_{11}$ by up to
$0.05$ near $15^{\circ}$--$20^{\circ}$, in $P_{22}/P_{11}$, $P_{33}/P_{11}$ and $P_{44}/P_{11}$ by
up to $0.04$, $0.06$ and $0.10$ beyond $150^{\circ}$, and in $P_{34}/P_{11}$ by up to $0.13$, its
negative extremum at $147^{\circ}$ being $-0.19$ against $-0.11$.

Figure~\ref{fig:spheroid_a}(g)--(l) shows a 10:1 spheroid with $\mt=1.78+0.01\ii$ at $kc=100$; the two
calculations are now at nearly the same order, $N_{\max}=274$ and $N_{\max}=266$. The normal-vector curves
again lie on the SVM reference in all six panels, to within $0.003$ in the normalized
elements. The radial curves follow it near forward
scattering and depart at large angles, by up to $0.10$ in $P_{22}/P_{11}$ and $P_{33}/P_{11}$,
$0.12$ in $P_{34}/P_{11}$ and $0.19$ in $P_{44}/P_{11}$; the peak of $P_{22}/P_{11}$ near
$168^{\circ}$ is $0.87$ against $0.94$.

Figure~\ref{fig:spheroid_b}(a)--(f) shows the same 3:1 shape at $kc=200$ with $\mt=1.33+0.01\ii$, where both
formulations are run at $N_{\max}=323$. The normal-vector
curves lie on the SVM reference in all six panels, to within $0.002$ in the four normalized
elements other than $P_{34}/P_{11}$ and to within $0.006$ in $P_{34}/P_{11}$.
The radial curves coincide with it in $P_{11}$, $P_{12}/P_{11}$, $P_{33}/P_{11}$ and $P_{44}/P_{11}$,
but in $P_{34}/P_{11}$ they oscillate down to $-0.077$ near $79^{\circ}$ (the SVM minimum there is
$-0.026$), and in $P_{22}/P_{11}$ the minimum is $0.952$ against $0.955$.
Because the reference here is exact, these departures belong to the radial truncation itself.
This block also shows IGOM at the same size, so that its accuracy can be measured against the
exact solution. IGOM departs from SVM in $P_{12}/P_{11}$, whose minimum is $-0.94$ near $80^{\circ}$
against $-0.82$ near $86^{\circ}$ (a difference of up to $0.21$ near $72^{\circ}$); in
$P_{33}/P_{11}$ and $P_{44}/P_{11}$, by up to $0.10$ and $0.11$ near $71^{\circ}$; and in
$P_{22}/P_{11}$, where it does not reproduce the shallow depression between $60^{\circ}$ and
$110^{\circ}$ ($0.975$ against $0.990$ at $90^{\circ}$) and its minimum is $0.969$ at
$135^{\circ}$ against $0.955$ at $139^{\circ}$. In $P_{34}/P_{11}$ it stays within $0.010$ of
zero and resolves none of the structure of $\pm0.03$ that SVM and the normal-vector calculation
share.

Figure~\ref{fig:spheroid_b}(g)--(l) shows a 3:1 spheroid with $\mt=1.33+0.005\ii$ at $kc=400$,
where the exact SVM reference is also available. The normal-vector curves reproduce the SVM
reference in all six panels: to within $0.003$ in $P_{12}/P_{11}$, $P_{22}/P_{11}$, $P_{33}/P_{11}$
and $P_{44}/P_{11}$. In $P_{34}/P_{11}$ they follow the rapid oscillations of the SVM values with
the same period and amplitude and agree with them to within $0.003$ beyond $90^{\circ}$, but
between $20^{\circ}$ and $70^{\circ}$ they lie below the SVM points by a smooth offset that reaches
$0.012$ near $41^{\circ}$; the same offset appears at $kc=200$, at $0.006$, where the SVM angular
grid resolves the oscillation, so it is not an artifact of the $1^{\circ}$ SVM sampling at
$kc=400$. The radial curves agree with SVM in
$P_{11}$ and in the same four normalized elements to within $0.007$, but in $P_{34}/P_{11}$ they
fall to $-0.08$ near $80^{\circ}$, where the SVM value is $-0.006$ and the normal-vector curve
stays within $\pm0.026$. IGOM departs from SVM in $P_{12}/P_{11}$ by up to $0.15$ near $69^{\circ}$,
in $P_{33}/P_{11}$ and $P_{44}/P_{11}$ by up to $0.07$ near $71^{\circ}$, and in $P_{22}/P_{11}$ by
up to $0.014$ near $149^{\circ}$; in $P_{34}/P_{11}$ it stays within $0.006$ of zero and resolves
none of the structure of $\pm0.02$ that SVM and the normal-vector calculation share. The panels,
angular ranges and signs of the IGOM departure are those found against the exact solution at
$kc=200$, so the difference is attributable to the asymptotic reference rather than to either
calculation. The feature in the radial curve is therefore a truncation artifact that the
normal-vector formulation removes.

\subsection{Snow aggregate and ice lollipop}
\label{sec:res_complex}

\begin{figure}[!tb]
\centering
\includegraphics[width=\textwidth]{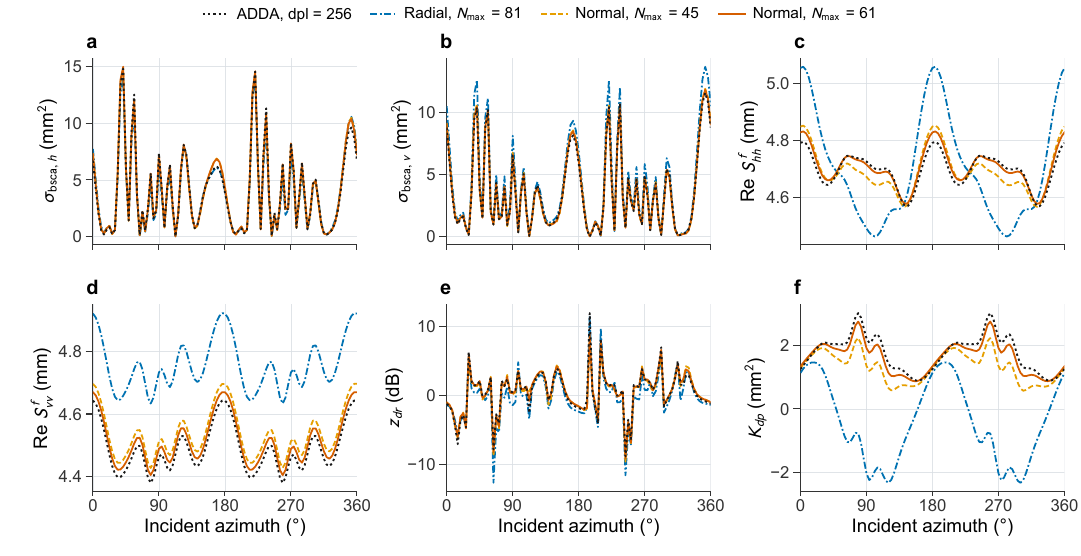}
\caption{\textbf{Scattering by the snow aggregate SN106 at 35.5\,GHz} ($kR_{\max}=9.43$,
$\mt=1.774824+0.000608\ii$) as a function of incident azimuth: (a) $\sigma_{\mathrm{bsca},h}$, (b) $\sigma_{\mathrm{bsca},v}$,
(c) $\operatorname{Re}S^{f}_{hh}$, (d) $\operatorname{Re}S^{f}_{vv}$, (e) differential
reflectivity $z_{dr}$, (f) $K_{dp}$. Dotted: ADDA at dpl $=256$; blue: radial IITM at $N_{\max}=81$; orange dashed and red: normal-vector IITM at $N_{\max}=45$
and $N_{\max}=61$.}
\label{fig:sn106}
\end{figure}

Snow aggregates are clusters of hexagonal-prism ice crystals; the widely used soft-spheroid
approximation can misrepresent their polarimetric radar variables \cite{wang2026}. Wang
et al.\ \cite{wang2026} generated 865 aggregates by simulating aggregation growth and computed their scattering
with the invariant-imbedding T-matrix method.
Figure~\ref{fig:sn106} shows one such aggregate, SN106, at 35.5\,GHz at a fixed orientation as a
function of incident azimuth, against the discrete-dipole approximation (ADDA)
\cite{yurkin2011} at a dipole density dpl $=256$ (dipoles per wavelength). The parameters of
its 106 columns are listed in Appendix~A. The normal-vector calculation at $N_{\max}=61$ follows ADDA in all
six panels: the copolar amplitudes to within $0.04$\,mm, $K_{dp}$ to within
$0.32\,\mathrm{mm}^{2}$ (peaks $2.76$ against $3.03\,\mathrm{mm}^{2}$), and $z_{dr}$ within
$0.3$\,dB at three quarters of the azimuths, with local excursions up to $1.7$\,dB and one spike
near $195^{\circ}$ ($8.9$ against $12.0$\,dB). At $N_{\max}=45$ the normal-vector values lie farther from ADDA ($K_{dp}$ peaks reach
$2.2\,\mathrm{mm}^{2}$), consistent with convergence in $N_{\max}$. At $N_{\max}=81$ the radial calculation still
gives $\sigma_{\mathrm{bsca},h}$ and $\sigma_{\mathrm{bsca},v}$ of the right magnitude, but it
develops narrow dips in $\sigma_{\mathrm{bsca},h}$ near $64^{\circ}$ and $244^{\circ}$ (down by
$58\%$ and $35\%$, respectively, relative to ADDA) and overshoots the peaks of $\sigma_{\mathrm{bsca},v}$ by up to
$2.2\,\mathrm{mm}^{2}$; it misses the copolar amplitudes: $\operatorname{Re}S^{f}_{hh}$ oscillates
between $4.46$ and $5.06$\,mm against $4.57$--$4.80$\,mm for ADDA, $\operatorname{Re}S^{f}_{vv}$
between $4.63$ and $4.92$\,mm against $4.38$--$4.64$\,mm, and $K_{dp}$ ranges from $-2.33$ to
$+1.47\,\mathrm{mm}^{2}$ where ADDA gives $0.89$--$3.03\,\mathrm{mm}^{2}$. $z_{dr}$ is
correspondingly low by up to $4.8$\,dB near its deepest minimum (at $63.75^{\circ}$, $-12.6$
against $-7.8$\,dB).

\begin{figure}[!tb]
\centering
\includegraphics[width=\textwidth]{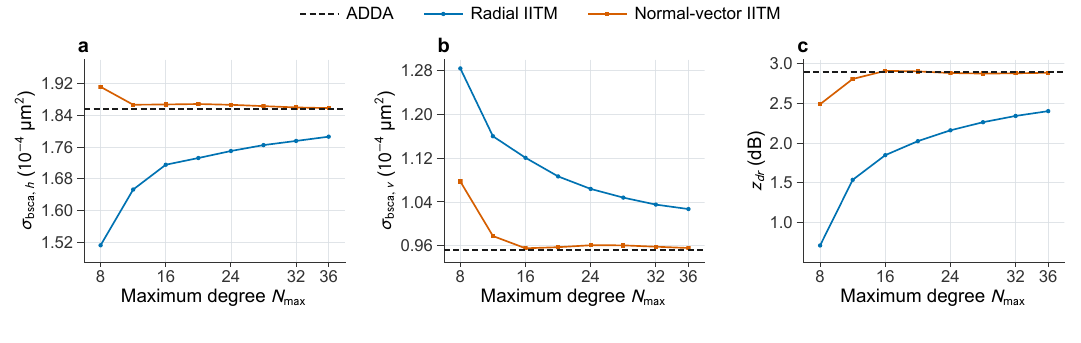}
\caption{\textbf{Polarimetric backscatter of an ice lollipop} (a sphere of diameter
$160\,\mu$m joined to a hexagonal prism of length $680\,\mu$m and width $120\,\mu$m, 2.7\,GHz,
$kR_{\max}=0.024$,
$\mt=1.785647+1.359959\times10^{-4}\ii$, horizontal orientation average) as a function
of maximum degree $N_{\max}$: (a) $\sigma_{\mathrm{bsca},h}$ and (b) $\sigma_{\mathrm{bsca},v}$ in units of
$10^{-4}\,\mu$m$^2$, (c) $z_{dr}$. Blue: radial formulation, $N_{\max}=8$--$36$; red:
normal-vector formulation, $N_{\max}=8$--$36$; dashed: ADDA with $2\,\mu$m dipoles (dpl $=55517.12$). Every point uses
120 radial layers, 1600 polar quadrature nodes per shell and analytic azimuthal integration.}
\label{fig:ice}
\end{figure}

Figure~\ref{fig:ice} adds a shape that is neither a spheroid nor an aggregate. Ice lollies are
drizzle-rimed columnar ice crystals, formed when a columnar crystal collides with a supercooled
drizzle droplet and identified in warm-front aircraft observations \cite{keppas2017}.
Keppas et al.\ \cite{keppas2017} report $z_{dr}$ of 0.3--1.6\,dB, and discrete-dipole calculations for a column
carrying a frozen droplet give 0.2--3.2\,dB, typically 1.5--2.2\,dB for horizontal orientation. The particle is a sphere of diameter $160\,\mu$m joined to a hexagonal prism
of length $680\,\mu$m and width $120\,\mu$m. At 2.7\,GHz ($kR_{\max}=0.024$, with $R_{\max}$ the radius of the circumscribing sphere), the scattering is averaged over horizontal orientation
and compared against ADDA with $2\,\mu$m dipole spacing (dpl $=55517.12$). The normal-vector calculation
reaches ADDA by $N_{\max}=16$: from there to $N_{\max}=36$ it agrees to within $0.9\%$ in
$\sigma_{\mathrm{bsca},h}$ and $\sigma_{\mathrm{bsca},v}$ and $0.02$\,dB in $z_{dr}$, which is
the level of the residual discretization error of the reference itself. Refining the ADDA grid
from $3\,\mu$m to $2\,\mu$m changes $\sigma_{\mathrm{bsca},h}$ by $0.55\%$,
$\sigma_{\mathrm{bsca},v}$ by $0.63\%$ and $z_{dr}$ by $0.003$\,dB (from $4\,\mu$m to
$3\,\mu$m, by $0.07\%$, $0.43\%$ and $0.016$\,dB; from $6\,\mu$m to $4\,\mu$m, by $1.3\%$,
$1.4\%$ and $0.005$\,dB), and the change in $z_{dr}$ is not monotonic.
At the
two lower orders the normal-vector errors are larger but already decreasing: at $N_{\max}=8$ they are
$3.1\%$ and $13.2\%$ in the two cross sections and $0.41$\,dB in $z_{dr}$, and at $N_{\max}=12$
they are $0.64\%$, $2.7\%$ and $0.09$\,dB. The ADDA value of $2.90$\,dB lies in the
discrete-dipole range reported for this shape \cite{keppas2017}. The radial sequence approaches ADDA more slowly: at $N_{\max}=36$, the
highest order reached, it is still $3.7\%$ below ADDA in $\sigma_{\mathrm{bsca},h}$
($1.786\times10^{-4}$ against $1.855\times10^{-4}\,\mu$m$^2$), $7.9\%$ above in
$\sigma_{\mathrm{bsca},v}$ and $0.49$\,dB below in $z_{dr}$, well above
the uncertainty of the reference. All radial points in
Figure~\ref{fig:ice} share the same grid and polar quadrature, so this residue is truncation
error. At $N_{\max}\ge38$ the double-precision radial recursion breaks down and the run is stopped
(Section~\ref{sec:discussion}); the normal-vector curve reaches the ADDA
values at $N_{\max}=16$.

\subsection{Convergence with truncation order}
\label{sec:res_conv}

\begin{figure}[!tb]
\centering
\includegraphics[width=\textwidth]{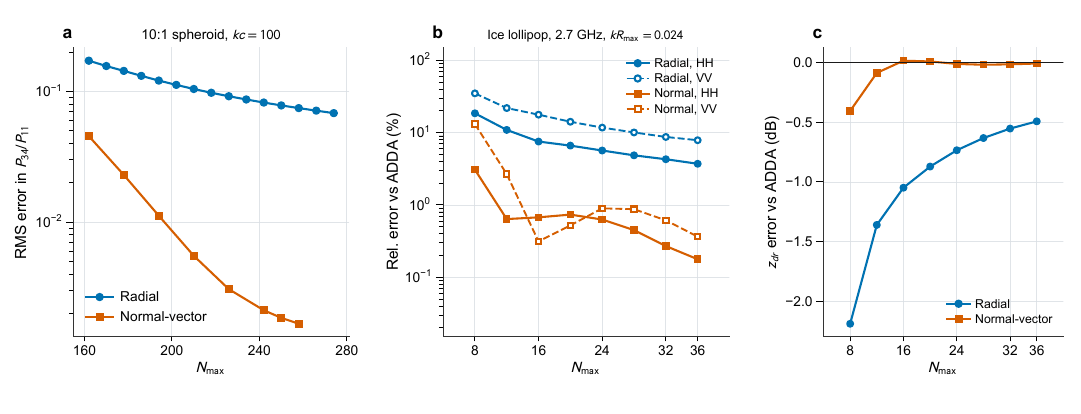}
\caption{\textbf{Convergence with truncation order.} (a) Root-mean-square error of $P_{34}/P_{11}$ with respect to the SVM reference for the 10:1 spheroid at $kc=100$ ($\mt=1.78+0.01\ii$) as a function of $N_{\max}$. (b) Relative error of $\sigma_{\mathrm{bsca},h}$ and $\sigma_{\mathrm{bsca},v}$ with respect to ADDA for the ice lollipop of Figure~\ref{fig:ice} ($kR_{\max}=0.024$); (c) error of $z_{dr}$ with respect to ADDA. Blue: radial formulation; red: normal-vector formulation; in (b),(c) every point uses the grid and polar quadrature of Figure~\ref{fig:ice}.}
\label{fig:conv}
\end{figure}

Figure~\ref{fig:conv}a plots the error of the two formulations against the truncation order
itself, for the 10:1 spheroid at $kc=100$. The error is the root-mean-square
departure of $P_{34}/P_{11}$ from the SVM reference over the scattering angle, for
$N_{\max}=162$ to $274$ for the radial formulation and to $258$ for the normal-vector one. The
radial error falls from $0.172$ to $0.075$ at $N_{\max}=258$ and $0.068$ at $N_{\max}=274$,
while the normal-vector error falls from $0.046$ to $0.0017$ at $N_{\max}=258$: it is lower at
every order, and at $N_{\max}=258$ it is about $45$ times smaller. The comparison is made at
equal $N_{\max}$, so the improvement is not bought with additional unknowns.

Figure~\ref{fig:conv}b,c does the same for the ice lollipop, using the ADDA solution as
reference. The radial cross sections approach ADDA but do not reach it at the highest order
computed, whereas the normal-vector calculation reaches ADDA at $N_{\max}=16$ and remains
there up to $N_{\max}=36$ (Section~\ref{sec:res_complex}).

\FloatBarrier
\section{Summary and conclusions}
\label{sec:discussion}

We have developed a normal-vector formulation of the invariant-imbedding T-matrix method,
from the volume integral equation to the iterative T-matrix. Like the radial formulation,
it is exact at the level of the volume integral equation, so any difference between the two
arises solely from truncation. Because the unknown $\bF_{\nu}$ is
continuous across an inclined interface where $\bE$ jumps, its multipole expansion
represents a smoother function, and the truncated solution therefore converges at a lower
or comparable order. The only cost is one extra step: the final iterative T-matrix
equations are the same except that $\bU$ is replaced by $\bX_{M}$, which requires the
additional inversion of $\bI_{M}-\bC_{M}$ in Eq.~\eqref{eq:X}.

The complete T-matrix calculations of Section~\ref{sec:results} confirm this prediction for
prolate spheroids, a snow aggregate and an ice lollipop: in every case the normal-vector
calculation reaches the reference solution at a lower or comparable truncation order,
whereas the radial calculation departs from it in the normalized phase-matrix elements and
the backscattering cross sections. For the 3:1 spheroid at $kc=400$, for example, the
normal-vector elements $P_{12}/P_{11}$, $P_{22}/P_{11}$, $P_{33}/P_{11}$ and $P_{44}/P_{11}$ agree
with the exact SVM solution to within $0.003$, and $P_{34}/P_{11}$ to within $0.012$, whereas the radial $P_{34}/P_{11}$ falls to $-0.08$ where the
SVM value is $-0.006$. The radial recursion
also becomes numerically unstable at high truncation orders. For the snow aggregate of Figure~\ref{fig:sn106}, increasing the
number of terms beyond the value shown drives the results far away from the ADDA reference,
whereas the normal-vector sequence remains stable. For the ice lollipop, the
double-precision radial recursion breaks down for $N_{\max}\ge38$, before a T-matrix is
formed, so the radial sequence of Figure~\ref{fig:ice} ends at $N_{\max}=36$. Therefore,
the normal-vector formulation is expected to be most advantageous for highly refractive,
highly elongated and geometrically complex particles, where the interfaces are strongly
inclined relative to $\hat{\br}$. The advantage is not restricted to large size parameters:
it also appears for the electrically small ice lollipop ($kR_{\max}=0.024$).

However, some limitations should be kept in view. For example, at a true edge the normal
is undefined and the field is singular in the continuum, so no choice of normal vector
removes the difficulty. The analysis is performed shell by shell and does not prove
convergence of the discrete operator to the continuous one as $M\to\infty$ at fixed
$N_{\max}$. Moreover, reciprocity is not built into the normal-vector matrix: on a shell
that crosses an interface, the non-reciprocal part of $\bX_{M}$ decreases only slowly
with the truncation order, so the projection of Eq.~\eqref{eq:recip}
must be applied at every finite order, whereas the radial formulation is reciprocal without
such an operation. In addition, when the radial calculation already reaches the required
accuracy, the normal-vector calculation is slower because of the additional inversion
required to form $\bX_{M}$.

Finally, it should be noted that the calculations reported here are intended as a proof of
concept rather than as a determination of the capability boundary of the algorithm: they
show that the formulation reproduces the reference solutions for representative geometries
and refractive indices, but do not establish the range of parameters over which it remains
accurate or stable. In future work, we will report comprehensively on the numerical
performance of the normal-vector IITM for a wide range of parameters (geometry, refractive
index and size), including the convergence of the discrete operator with $M$ and $N_{\max}$
and its behavior at high contrast.

\clearpage
\section*{Appendix A. Geometry of the snow aggregate SN106}
\label{app:sn106}

Table~\ref{tab:sn106} lists the 106 hexagonal columns that compose SN106
(Figure~\ref{fig:sn106}) in the aggregate frame; they are those of Ref.~\cite{wang2026},
and the aggregate has $kR_{\max}=9.43$ at 35.5\,GHz. Each column is a regular hexagonal prism
with its axis along the local $z$ axis: $L$ is the distance between the two basal faces, $W$
is the distance between opposite vertices of the basal hexagon, one vertex of the upper basal
face being at $(W/2,0,L/2)$, and the orientation is the rotation
$R_{z}(\alpha)R_{y}(\beta)R_{z}(\gamma)$. Lengths and coordinates are in mm and angles in
degrees.

\begin{center}
\footnotesize
\begin{longtable}{r r r r r r r r r}
\caption{Parameters of the 106 hexagonal columns of SN106. $L$: length; $W$: width;
$(x,y,z)$: center; $(\alpha,\beta,\gamma)$: Euler angles. Lengths and coordinates in mm,
angles in degrees.}\label{tab:sn106}\\
\toprule
$i$ & $L$ & $W$ & $x$ & $y$ & $z$ & $\alpha$ & $\beta$ & $\gamma$ \\
\midrule
\endfirsthead
\multicolumn{9}{l}{\footnotesize Table~\ref{tab:sn106} (continued)}\\
\toprule
$i$ & $L$ & $W$ & $x$ & $y$ & $z$ & $\alpha$ & $\beta$ & $\gamma$ \\
\midrule
\endhead
\midrule
\multicolumn{9}{r}{\footnotesize continued on next page}\\
\endfoot
\bottomrule
\endlastfoot
1 & 1.7714 & 0.5793 & 4.4997 & 5.0359 & -0.4842 & 202.82 & 130.14 & 231.15 \\
2 & 1.6835 & 0.5555 & 5.0936 & 5.6565 & 1.9238 & 274.10 & 74.59 & 358.88 \\
3 & 3.2264 & 0.9514 & 11.3826 & -2.3186 & 1.3130 & 79.49 & 59.35 & 42.44 \\
4 & 0.9390 & 0.3437 & 6.7504 & 1.8602 & -1.4299 & 306.92 & 120.53 & 102.76 \\
5 & 1.9913 & 0.6381 & 4.8730 & 5.1157 & -1.6061 & 288.10 & 66.49 & 308.97 \\
6 & 2.5199 & 0.7753 & 4.2099 & 5.1066 & -1.5988 & 108.10 & 113.51 & 51.03 \\
7 & 1.8153 & 0.5912 & 3.9029 & 2.7980 & 4.1623 & 265.54 & 110.90 & 290.87 \\
8 & 1.8593 & 0.6029 & 7.9336 & -0.3670 & -1.8556 & 136.39 & 41.38 & 45.09 \\
9 & 1.2450 & 0.4332 & 6.5398 & 2.8140 & -0.9255 & 152.53 & 122.76 & 70.43 \\
10 & 1.2450 & 0.4332 & 4.0558 & 1.8242 & 3.6033 & 68.64 & 158.25 & 134.24 \\
11 & 3.6244 & 1.0478 & 5.6689 & 2.7639 & 3.0282 & 202.28 & 105.40 & 74.44 \\
12 & 1.2450 & 0.4332 & 5.3254 & 3.8517 & 2.7567 & 248.64 & 21.75 & 106.51 \\
13 & 2.6963 & 0.8200 & 6.6445 & 3.1025 & 2.4250 & 146.08 & 85.04 & 8.79 \\
14 & 1.8153 & 0.5911 & 7.8110 & 1.9342 & 2.5379 & 248.64 & 21.75 & 226.51 \\
15 & 2.0352 & 0.6497 & 7.0127 & 1.0371 & -1.5325 & 215.67 & 44.02 & 321.77 \\
16 & 1.5956 & 0.5315 & 5.7928 & 3.4127 & -0.9574 & 102.90 & 147.15 & 235.25 \\
17 & 3.3147 & 0.9730 & 7.1462 & 1.6830 & -0.9198 & 322.44 & 116.47 & 50.20 \\
18 & 1.8153 & 0.5911 & 7.2209 & 2.4610 & 0.6028 & 204.29 & 133.45 & 262.12 \\
19 & 2.3876 & 0.7414 & 7.2803 & 3.4112 & 1.9196 & 322.44 & 116.47 & 350.20 \\
20 & 1.2012 & 0.4206 & 7.8423 & 1.7874 & 1.6850 & 309.73 & 27.62 & 110.04 \\
21 & 1.8153 & 0.5912 & 4.6674 & 3.5831 & 3.6902 & 140.04 & 82.75 & 129.44 \\
22 & 1.8593 & 0.6029 & 5.4545 & 2.2553 & 3.5777 & 320.04 & 97.25 & 230.56 \\
23 & 1.3764 & 0.4705 & 5.7784 & 2.3129 & -1.7134 & 55.18 & 103.97 & 118.49 \\
24 & 1.7275 & 0.5674 & 5.5253 & 2.6601 & -0.9943 & 287.64 & 106.27 & 62.68 \\
25 & 1.8153 & 0.5911 & 5.7398 & 4.2509 & -0.9773 & 214.08 & 122.32 & 208.17 \\
26 & 2.8729 & 0.8642 & 5.6209 & 5.2278 & 2.9547 & 322.44 & 116.47 & 216.67 \\
27 & 1.8153 & 0.5912 & 5.7843 & -0.0240 & 0.3087 & 189.08 & 130.84 & 251.88 \\
28 & 1.0700 & 0.3825 & 5.4910 & -0.2630 & -0.6427 & 85.28 & 57.94 & 238.04 \\
29 & 2.0352 & 0.6497 & 4.9068 & -1.4027 & -2.0868 & 174.24 & 91.66 & 327.93 \\
30 & 3.3147 & 0.9730 & 6.0675 & 0.0182 & -0.8478 & 85.28 & 57.94 & 118.04 \\
31 & 1.5518 & 0.5194 & 5.5857 & -2.0600 & -2.0837 & 35.67 & 135.98 & 169.79 \\
32 & 1.2012 & 0.4206 & 7.0580 & -0.4872 & -1.3253 & 174.24 & 91.66 & 147.93 \\
33 & 3.0054 & 0.8971 & 5.0929 & 1.0053 & 2.9075 & 319.72 & 44.16 & 321.11 \\
34 & 1.0264 & 0.3696 & 8.3285 & 0.4715 & -1.1606 & 201.34 & 95.41 & 237.55 \\
35 & 2.7847 & 0.8421 & 10.5175 & -1.4135 & 1.0829 & 147.88 & 65.45 & 7.45 \\
36 & 3.5359 & 1.0265 & 9.8713 & -1.5735 & 0.5770 & 147.88 & 65.45 & 187.45 \\
37 & 2.1233 & 0.6728 & 8.6056 & -0.3213 & -0.2453 & 102.90 & 147.15 & 229.98 \\
38 & 1.7714 & 0.5793 & 10.8129 & -2.0209 & -0.6680 & 327.88 & 114.55 & 232.55 \\
39 & 3.4917 & 1.0159 & 4.1190 & 4.1560 & 2.1686 & 67.45 & 117.80 & 171.09 \\
40 & 1.2012 & 0.4206 & 3.5941 & 3.0574 & 2.0837 & 177.63 & 59.41 & 46.52 \\
41 & 1.7714 & 0.5793 & 3.3501 & 3.1132 & 1.6888 & 67.45 & 117.80 & 111.09 \\
42 & 1.3764 & 0.4705 & 6.4718 & 3.8787 & 3.5433 & 10.68 & 118.39 & 104.14 \\
43 & 2.3434 & 0.7301 & 7.7259 & 5.3356 & 4.0916 & 206.49 & 119.68 & 136.07 \\
44 & 2.2114 & 0.6958 & 7.6862 & 4.8075 & 3.4564 & 26.49 & 60.32 & 103.93 \\
45 & 1.5518 & 0.5194 & 7.7924 & 5.3322 & 4.7570 & 206.49 & 119.68 & 196.07 \\
46 & 2.5639 & 0.7865 & 6.5967 & 6.0380 & 2.0490 & 183.80 & 88.92 & 21.46 \\
47 & 1.4203 & 0.4828 & 7.3678 & 2.3068 & -2.9942 & 213.74 & 40.87 & 143.19 \\
48 & 2.1674 & 0.6844 & 6.4262 & 2.2048 & -2.3898 & 141.69 & 104.93 & 51.50 \\
49 & 1.6395 & 0.5435 & 2.8358 & 2.5605 & 0.7741 & 297.59 & 89.82 & 115.62 \\
50 & 0.8084 & 0.3039 & 3.2310 & 2.0534 & 1.9552 & 242.48 & 60.62 & 191.29 \\
51 & 2.5198 & 0.7753 & 2.7315 & 1.9008 & 1.7400 & 242.48 & 60.62 & 131.29 \\
52 & 2.7404 & 0.8311 & 2.2902 & 2.4526 & 1.2172 & 253.73 & 119.65 & 251.32 \\
53 & 1.9033 & 0.6147 & 4.0791 & 0.0794 & 2.3476 & 242.48 & 60.62 & 71.29 \\
54 & 2.6963 & 0.8200 & 3.3487 & 0.8240 & 2.1152 & 319.06 & 41.99 & 318.15 \\
55 & 3.0054 & 0.8971 & 3.8719 & 2.8455 & 0.5867 & 36.77 & 64.69 & 265.88 \\
56 & 1.3325 & 0.4581 & 3.2548 & 0.6502 & 1.3781 & 20.22 & 75.37 & 282.59 \\
57 & 2.2994 & 0.7187 & 4.0328 & 0.8311 & 0.1748 & 237.19 & 108.71 & 112.94 \\
58 & 1.0700 & 0.3825 & 4.0803 & -0.4803 & 2.2290 & 193.02 & 111.79 & 15.16 \\
59 & 2.2994 & 0.7187 & 2.4306 & -0.5997 & 1.7781 & 13.02 & 68.21 & 164.84 \\
60 & 3.4031 & 0.9945 & 2.9797 & -1.7367 & 0.1490 & 303.29 & 130.90 & 209.42 \\
61 & 1.7275 & 0.5674 & 3.0721 & -0.3160 & 0.2275 & 237.19 & 108.71 & 172.94 \\
62 & 1.1575 & 0.4080 & 11.7725 & -2.0828 & 2.1059 & 35.91 & 75.84 & 59.95 \\
63 & 1.1575 & 0.4080 & 7.0126 & 3.1824 & 4.0577 & 216.23 & 108.62 & 318.54 \\
64 & 1.4640 & 0.4950 & -3.8442 & -2.4471 & 3.7727 & 16.51 & 90.04 & 24.03 \\
65 & 1.5956 & 0.5315 & -3.1611 & -1.1611 & 4.8292 & 328.55 & 30.99 & 172.28 \\
66 & 1.6395 & 0.5435 & -5.8233 & -1.6612 & 1.9698 & 85.58 & 90.56 & 190.65 \\
67 & 1.2886 & 0.4457 & -7.6103 & 1.3746 & 4.6398 & 336.69 & 86.75 & 273.10 \\
68 & 0.8084 & 0.3039 & -8.3073 & 0.4920 & 4.4124 & 290.77 & 41.18 & 355.91 \\
69 & 1.9032 & 0.6147 & -7.8515 & 1.4537 & 2.8497 & 279.88 & 160.92 & 351.75 \\
70 & 2.6521 & 0.8088 & -8.3768 & 1.2796 & 4.2058 & 290.77 & 41.18 & 175.91 \\
71 & 0.6346 & 0.2493 & -8.6216 & 0.5102 & 5.3325 & 59.02 & 97.30 & 96.66 \\
72 & 1.1575 & 0.4080 & -4.8379 & -0.9525 & 3.1820 & 167.53 & 137.36 & 323.05 \\
73 & 1.8152 & 0.5911 & -6.7764 & -1.5507 & 2.1535 & 187.74 & 108.84 & 214.51 \\
74 & 3.7571 & 1.0795 & -4.5986 & -1.7522 & 3.4722 & 187.74 & 108.84 & 154.51 \\
75 & 2.3434 & 0.7301 & -7.0822 & -0.9977 & 2.1746 & 187.74 & 108.84 & 214.51 \\
76 & 1.7714 & 0.5793 & -8.1003 & -0.3471 & 1.5194 & 128.38 & 154.33 & 229.91 \\
77 & 0.4615 & 0.1923 & -4.4514 & -1.9483 & 2.9472 & 173.81 & 109.35 & 29.94 \\
78 & 1.5079 & 0.5072 & -3.0583 & -0.8290 & 3.8409 & 240.10 & 144.94 & 69.00 \\
79 & 2.7403 & 0.8310 & -7.3342 & 1.3622 & 0.7770 & 157.83 & 98.98 & 175.43 \\
80 & 2.7403 & 0.8310 & -8.4669 & 1.1851 & 1.9715 & 106.49 & 65.97 & 122.94 \\
81 & 2.7403 & 0.8310 & -8.7732 & 1.1389 & 0.9341 & 337.83 & 81.02 & 304.57 \\
82 & 1.9913 & 0.6381 & -6.5850 & 0.0909 & 2.8425 & 305.18 & 140.34 & 302.83 \\
83 & 2.5198 & 0.7752 & -10.0671 & 1.2624 & -0.3787 & 217.50 & 124.29 & 259.90 \\
84 & 1.0700 & 0.3825 & -6.2286 & 0.8741 & 0.3956 & 198.88 & 78.86 & 354.61 \\
85 & 2.2994 & 0.7187 & -8.6975 & 2.5029 & -0.4494 & 296.50 & 120.38 & 121.05 \\
86 & 1.2449 & 0.4332 & -9.6175 & 2.1655 & -2.7142 & 294.83 & 38.60 & 181.45 \\
87 & 1.2449 & 0.4332 & -9.7384 & 1.7459 & -2.7359 & 344.97 & 82.38 & 33.57 \\
88 & 1.7714 & 0.5793 & -8.9063 & 1.6568 & -0.6906 & 114.83 & 141.40 & 58.55 \\
89 & 2.6962 & 0.8199 & -9.5395 & 1.5902 & -1.1672 & 114.83 & 141.40 & 358.55 \\
90 & 0.9390 & 0.3436 & -9.3777 & 2.2073 & -1.0063 & 114.83 & 141.40 & 298.54 \\
91 & 1.5956 & 0.5315 & -10.1423 & 2.6279 & -1.4992 & 203.97 & 49.54 & 193.92 \\
92 & 1.1575 & 0.4080 & -8.7122 & 0.8428 & -0.6289 & 45.26 & 64.29 & 156.21 \\
93 & 1.9032 & 0.6147 & -11.6508 & 1.8947 & -0.0630 & 201.70 & 51.27 & 255.37 \\
94 & 2.2554 & 0.7073 & -11.1074 & 2.5658 & -0.1712 & 21.70 & 128.73 & 284.63 \\
95 & 3.0054 & 0.8971 & -10.8887 & 3.3564 & -0.8797 & 21.70 & 128.73 & 44.63 \\
96 & 2.8728 & 0.8642 & -9.2043 & 2.9224 & 0.8999 & 47.07 & 39.15 & 333.55 \\
97 & 1.2449 & 0.4332 & -9.8592 & 3.3852 & -0.2460 & 295.98 & 73.67 & 353.91 \\
98 & 1.4640 & 0.4950 & 3.5697 & -0.5903 & 3.6218 & 246.62 & 97.21 & 173.66 \\
99 & 1.7714 & 0.5793 & 4.0671 & -0.2708 & 4.0215 & 124.88 & 55.11 & 223.05 \\
100 & 1.6395 & 0.5435 & 4.4034 & 0.1016 & 4.5707 & 15.40 & 116.51 & 356.75 \\
101 & 2.0352 & 0.6497 & 2.8244 & -0.1992 & 3.6320 & 15.40 & 116.51 & 116.75 \\
102 & 3.1380 & 0.9297 & -1.4718 & -0.1094 & 3.2834 & 195.40 & 63.49 & 123.25 \\
103 & 1.5079 & 0.5072 & 0.0938 & 0.5444 & 2.6504 & 146.94 & 143.04 & 227.94 \\
104 & 2.3875 & 0.7414 & 1.2861 & -0.2578 & 3.6267 & 326.94 & 36.96 & 252.06 \\
105 & 0.8084 & 0.3039 & 0.6155 & 0.7526 & 2.3718 & 15.40 & 116.51 & 236.75 \\
106 & 1.2886 & 0.4457 & -2.3539 & -0.4333 & 2.9613 & 66.62 & 82.79 & 306.34 \\
\end{longtable}
\end{center}

\section*{Acknowledgements}
This work was supported by the National Natural Science Foundation of China under Grant
U2342213 and Grant 42575077. We thank the late Michael I. Mishchenko for his open-source
EBCM T-matrix code, Jiachen Ding for providing the separation-of-variables results used as
references in Section~\ref{sec:results}, Xuanyao Wang for defining the geometry of the snow
ice crystals, and Maxim A. Yurkin for providing the ADDA code.

\section*{CRediT authorship contribution statement}

\textbf{Lei Bi:} Conceptualization, Methodology, Software, Formal analysis, Writing -- original
draft, Funding acquisition. \textbf{Shengbin Zhao:} Conceptualization, Software, Validation, Formal analysis,
Visualization, Writing -- review \& editing.

\section*{Declaration of competing interest}

The authors declare that they have no known competing financial interests or personal
relationships that could have appeared to influence the work reported in this paper.

\section*{Declaration of generative AI and AI-assisted technologies in the writing process}

During the preparation of this work the authors used DeepSeek-V4.1-Flash to improve the
language and clarity of the text. After using this tool, the authors reviewed and edited the
content as needed and take full responsibility for the content of the publication.

\section*{Data availability}

The data supporting the findings of this study, namely the numerical results shown in
Figures~\ref{fig:spheroid_a}--\ref{fig:conv} and Tables~\ref{tab:sizes}--\ref{tab:eff}, the column parameters of SN106 listed in Appendix~A,
and the scripts that generate the figures, are available from the corresponding author upon
reasonable request.

\end{document}